\documentclass[pdflatex,sn-mathphys-num]{sn-jnl}

\usepackage{graphicx}
\usepackage{amsmath}
\usepackage{amssymb}
\usepackage{bm}
\usepackage{xcolor}
\usepackage{url}
\usepackage{epstopdf}

\begin{document}

\title{Josephson dynamics of Bose--Einstein condensates in
two-dimensional $\mathcal{PT}$-symmetric dual-core traps}

\author[1]{\fnm{Akbar M.} \sur{Shermakhmatov}}

\author[2,3]{\fnm{Sherzod R.} \sur{Otajonov}}

\author[2]{\fnm{Fatkhulla Kh.} \sur{Abdullaev}}

\affil[1]{\orgname{Institute of Theoretical Physics,
National University of Uzbekistan},
\city{Tashkent}, \postcode{100174}, \country{Uzbekistan}}

\affil[2]{\orgname{Uzbekistan Academy of Sciences S. A. Azimov Physical-Technical Institute},
\street{Ch. Aytmatov str., 2-B},
\city{Tashkent}, \postcode{100084}, \country{Uzbekistan}}

\affil[3]{\orgname{Department of Theoretical Physics,
National University of Uzbekistan},
\city{Tashkent}, \postcode{100174}, \country{Uzbekistan}}

\abstract{We examine the dynamics of a two-component Bose-Einstein condensate (BEC) confined in a two-dimensional parity-time~($\mathcal{PT}$)-symmetric dual-core trap, including beyond-mean-field effects. We investigate Josephson oscillations  (JOs) in both homogeneous BECs and quantum droplets (QDs) under the combined effects of tunneling, balanced gain and loss, and quantum fluctuations. For the homogeneous BEC, we derive analytical expressions for the small-amplitude Josephson frequencies and critical densities and compare the analytical predictions with numerical results. These results allow us to identify parameter regions supporting small-amplitude JOs. For QDs, we explore the dependence of the Josephson frequencies on the system parameters and find that increasing the gain-loss strength can markedly reduce these frequencies. Numerical simulations of the extended Gross-Pitaevskii equations show that QDs remain dynamically robust over the simulated time intervals in parameter regions supporting regular JOs. We numerically identify two critical values of the tunneling strength corresponding to the onset of regular JOs and dynamical localization in the gain core. For smaller initial norms, these thresholds are separated, whereas they approach each other as the initial norm increases. Below the localization threshold, atoms become predominantly localized in the gain core. In the intermediate region, population oscillations with strongly varying amplitudes may occur, accompanied by droplet deformation. In one representative case, regular oscillations reemerge following substantial growth of the total norm.}


\maketitle

\section{Introduction}
\label{intro}

The possibility of stabilizing collapsing Bose-Bose mixtures through quantum fluctuations was demonstrated in the seminal work \cite{Petrov2015}. Beyond-mean-field effects in BECs are described by the Lee-Huang-Yang (LHY) correction to the condensate ground-state energy. In three dimensions (3D), this correction is repulsive, and the corresponding energy density is proportional to $n^{5/2}$, where $n$ is the condensate density \cite{LHY}. Thus, in a Bose-Bose mixture with repulsive intraspecies and attractive interspecies interactions, stabilization is possible in the parameter regime where mean-field theory predicts collapse. In two dimensions (2D), the effective nonlinear term depends logarithmically on the density $n$, whereas in one dimension (1D), the LHY correction is attractive, with an energy density proportional to $-n^{3/2}$. Under these conditions, quantum droplets (QDs) can form due to the combined effects of quantum pressure, residual mean-field nonlinearities, and effective nonlinearities arising from LHY corrections \cite{PA2016}.

Theoretical studies show that QDs can also exist in systems other than Bose-Bose mixtures, including dipolar BECs with competing local and dipolar mean-field interactions when quantum fluctuations are taken into account \cite{Chomaz2016, Edler2017}, Fermi-Bose mixtures \cite{Rakshit2019}, and other systems (see the review \cite{Review1}). Experimentally, QDs have been observed in Bose-Bose mixtures \cite{Cabrera2018, Semeghini2018} and dipolar BECs~\cite{Ferrier2016, Schmidt2016}.

Significant progress has been made in understanding the properties and dynamics of QDs and vortices in different settings. These studies address the existence of QDs in different spatial dimensions \cite{Malomed2022, AM2018}, the dynamics of QDs in various external potentials, and the formation and stability of kink states \cite{Kartashov2022}. The role of quantum fluctuations in Josephson phenomena in BEC systems has been investigated in Refs.~\cite{Abdullaev2023,Bardin,Wysocki,Otajonov2026,Abdullaev2026,Abdullaev2025}.
The studies discussed above mainly concern conservative systems. In realistic systems, however, atom loss and, where applicable, gain should also be considered.

Systems with $\mathcal{PT}$ symmetry form an important class of non-Hermitian systems. In the pioneering work \cite{Bender}, it was demonstrated that $\mathcal{PT}$-symmetric Hamiltonians can possess entirely real spectra within certain parameter regions. In systems with balanced gain and loss, exceeding a critical gain-loss strength can lead to complex eigenvalues, signaling spontaneous breaking of $\mathcal{PT}$ symmetry.

These ideas have found numerous applications, particularly in optics and BECs \cite{Konotop,Sukhorukov,Christodoulides}. An important example is the dual-core coupler, which has been extensively studied in both $\mathcal{PT}$-symmetric and conservative settings \cite{Ramezani2010,Sukhorukov2010,Abdullaev2011,Abdullaev2009,Liu2019}. Such systems exhibit phenomena such as optical switching, optical diode effects, and spontaneous symmetry breaking. In the context of BECs, the analogous system consists of ultracold atoms confined in a $\mathcal{PT}$-symmetric double-well trap \cite{Single,Schnabel,Kreibich2013,Kreibich2014}.

Exceptional points, at which eigenvalues and the corresponding eigenvectors coalesce, are highly sensitive to perturbations. Complex eigenvalues may emerge beyond such points. These properties of $\mathcal{PT}$ symmetry and non-Hermitian dynamics are important for generating and controlling light beams in optical systems and matter waves in BECs, with potential applications in photonics and atomtronics \cite{devices, Amico2022}.

These developments motivate an investigation of the combined effects of $\mathcal{PT}$-symmetric gain and loss and quantum fluctuations on BEC dynamics, particularly on the dynamics of QDs. The observation of a pure LHY fluid \cite{Skov} illustrates the importance of quantum fluctuations. Here, we consider the logarithmic effective nonlinearity of a 2D Bose-Bose mixture, which includes both the residual mean-field interaction and quantum fluctuations. Recently, the existence and stability of QDs in one- and two-dimensional $\mathcal{PT}$-symmetric BECs have been investigated in Refs.~\cite{Zhou2020, Malomed2023, Hu2025}. In particular, the recovery of stability at large norms was reported for 1D droplets in $\mathcal{PT}$-symmetric dual-core couplers \cite{Zhou2020}. We examine the corresponding population-transfer dynamics for the two-dimensional logarithmic model without an in-plane lattice.

The system under consideration is a 2D BEC confined in a dual-core $\mathcal{PT}$-symmetric trap with balanced gain and loss between the two cores. It is described by two tunnel-coupled extended Gross-Pitaevskii equations that account for beyond-mean-field effects. In 2D, the effective nonlinear term incorporating quantum fluctuations depends logarithmically on the BEC density $n$. We consider both homogeneous condensates and spatially localized QDs in the cores. The structure of the article is as follows. In Sec.~\ref{Model}, we describe the model. In Sec.~\ref{Homogeneous}, we study the stationary states, bifurcations, switching phenomena, and Josephson frequencies for a homogeneous BEC. We investigate Josephson oscillations between quantum droplets in Sec.~\ref{JOs_droplet}. We summarize the results and discuss possible directions for future research in the conclusion.

\section{Model} 
\label{Model}
To describe the two-component BEC confined in the two-dimensional $\mathcal{PT}$-symmetric dual-core trap, we employ the extended Gross-Pitaevskii equations. We assume a symmetric mixture and adopt the scalar approximation, $\psi_1^{(j)}=\psi_2^{(j)}=\Psi_j/\sqrt{2}$, $j=1,2$, in which the two atomic species share the same wave function within each core~\cite{Petrov2015, PA2016}. We also assume that the tunneling and gain-loss terms act equally on both species. The governing equations for $\Psi_1$ and $\Psi_2$ are then
\begin{eqnarray} \label{GPE}
& i\hbar\Psi_{1,T}=-\frac{\hbar^2}{2m}\nabla^2\Psi_1 + \frac{\bar g}{2} |\Psi_1|^2\Psi_1 \ln \left(\frac{|\Psi_1|^2}{2\sqrt{e}n_0}\right)-\bar K\Psi_2 + i\bar{\gamma}\Psi_1, 
\nonumber \\
& i\hbar\Psi_{2,T}=-\frac{\hbar^2}{2m}\nabla^2\Psi_2  +
\frac{\bar g}{2}|\Psi_2|^2\Psi_2 \ln(\frac{|\Psi_2|^2}{2\sqrt{e}n_0}) -\bar K\Psi_1 -i\bar{\gamma}\Psi_2,
\end{eqnarray}
where $\nabla^2=\partial_{XX}+\partial_{YY}$, $m$ is the atomic mass, $\bar K$ is the tunneling coefficient between the cores, and $\bar\gamma$ is the gain-loss strength. The nonlinear coefficient $\bar g$ and the equilibrium density $n_0$ are given by
$$
\bar{g}=\frac{8\pi \hbar^2}{m \ln^2(a_{12}/a)},\ n_0 = \frac{e^{-2\gamma_E - 3/2}}{2\pi a a_{12}}\ln \left(\frac{a_{12}}{a}\right),
$$
where $a_{12}>0$ is the two-dimensional interspecies scattering length, $a=\sqrt{a_{11}a_{22}}>0$ is the geometric mean of the intraspecies scattering lengths (with $a_{11}=a_{22}=a$ in the symmetric case), $n_0$ is the equilibrium density of each species, and $\gamma_E$ is the Euler-Mascheroni constant. The weak-coupling expression assumes $\ln(a_{12}/a)\gg1$ \cite{PA2016}. The relationship between the effective 2D and corresponding 3D scattering lengths is given by \cite{PA2016,Petrov2001}
$$
a_{ij}^{(2D)} =
\left(\frac{4\pi}{B}\right)^{1/2}
l_{\perp}
\exp\left[
-\gamma_E -
\sqrt{\frac{\pi}{2}}\frac{l_{\perp}}{a_{ij}^{(3D)}}
\right],
$$
where $B=0.915$, $l_{\perp}=\sqrt{\hbar/(m\omega_\perp)}$ denotes the harmonic oscillator length, and $\omega_{\perp}$ denotes the transverse confinement frequency.
The gain and loss of atoms in a two-core coupler can be modeled by embedding the two-core system in a four-core system with two additional, time-dependent reservoir cores. Following Refs.~\cite{Kreibich2013,Kreibich2014}, the two inner cores can realize an effective $\mathcal{PT}$-symmetric system through controlled tunneling to and from the outer cores. Here we assume ideal linear gain and loss, without reservoir depletion or gain saturation.  
Using the dimensionless variables introduced in Ref.~\cite{Otajonov2026}, we write Eq.~(\ref{GPE}) in the form 
\begin{eqnarray} \label{sys1}
   &iu_t + \frac{1}{2}\nabla^2 u - g\ln(|u|^2) |u|^2 u + K v - i\gamma u=0, 
\nonumber \\
&iv_t +\frac{1}{2}\nabla^2 v -g\ln(|v|^2)|v|^2 v + K u + i\gamma v=0,
\end{eqnarray}
here,
$$
\begin{aligned}
\nabla^2 &= \partial_{xx}+\partial_{yy}, \quad
g=\frac{8\pi l_{\perp}^2 \sqrt{e}n_0}{\ln^2(a_{12}/a)}, \quad
K=\frac{\bar K}{\hbar\omega_\perp}, \quad
\gamma=\frac{\bar\gamma}{\hbar\omega_\perp},\\
t &= T\omega_\perp, \quad
x(y)=X(Y)/l_\perp,\quad
l_\perp = \sqrt{\frac{\hbar}{m\omega_\perp}}, \quad
\Psi_{1(2)}= 2^{1/2} e^{1/4} n_0^{1/2} u(v).
\end{aligned}
$$
For $\gamma>0$, the first core experiences linear gain and the second linear loss. Tunneling can also transfer atoms between the two cores. For $\gamma<0$, the roles of the cores are reversed. Unless stated otherwise, we take $K>0$, $g>0$, and $\gamma\geq0$. The dimensionless norms $N_1=\int |u|^2\,dx\,dy$ and $N_2=\int |v|^2\,dx\,dy$ are proportional to the physical atom numbers in each core, $N_j^{\mathrm{phys}}=2\sqrt{e}\,n_0l_\perp^2 N_j$. In what follows, atom numbers refer to these dimensionless norms. The effective two-dimensional description assumes that the characteristic in-plane energies are small compared with $\hbar\omega_\perp$.

\section{The homogeneous BEC case} 
\label{Homogeneous}

\begin{figure}[htbp]
  \centerline{ \includegraphics[width=4.3 cm]{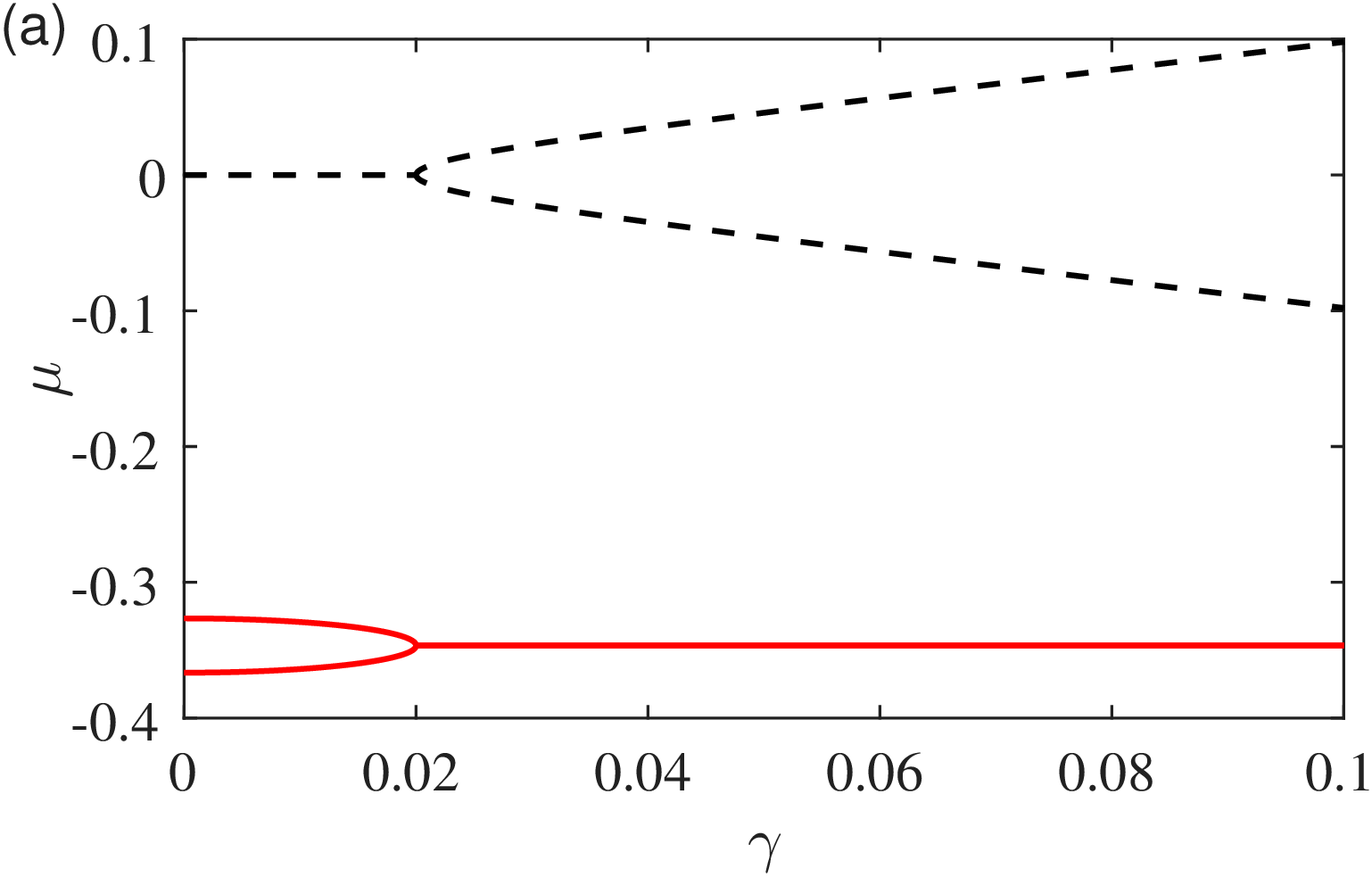}  
  \includegraphics[width=4.3 cm]{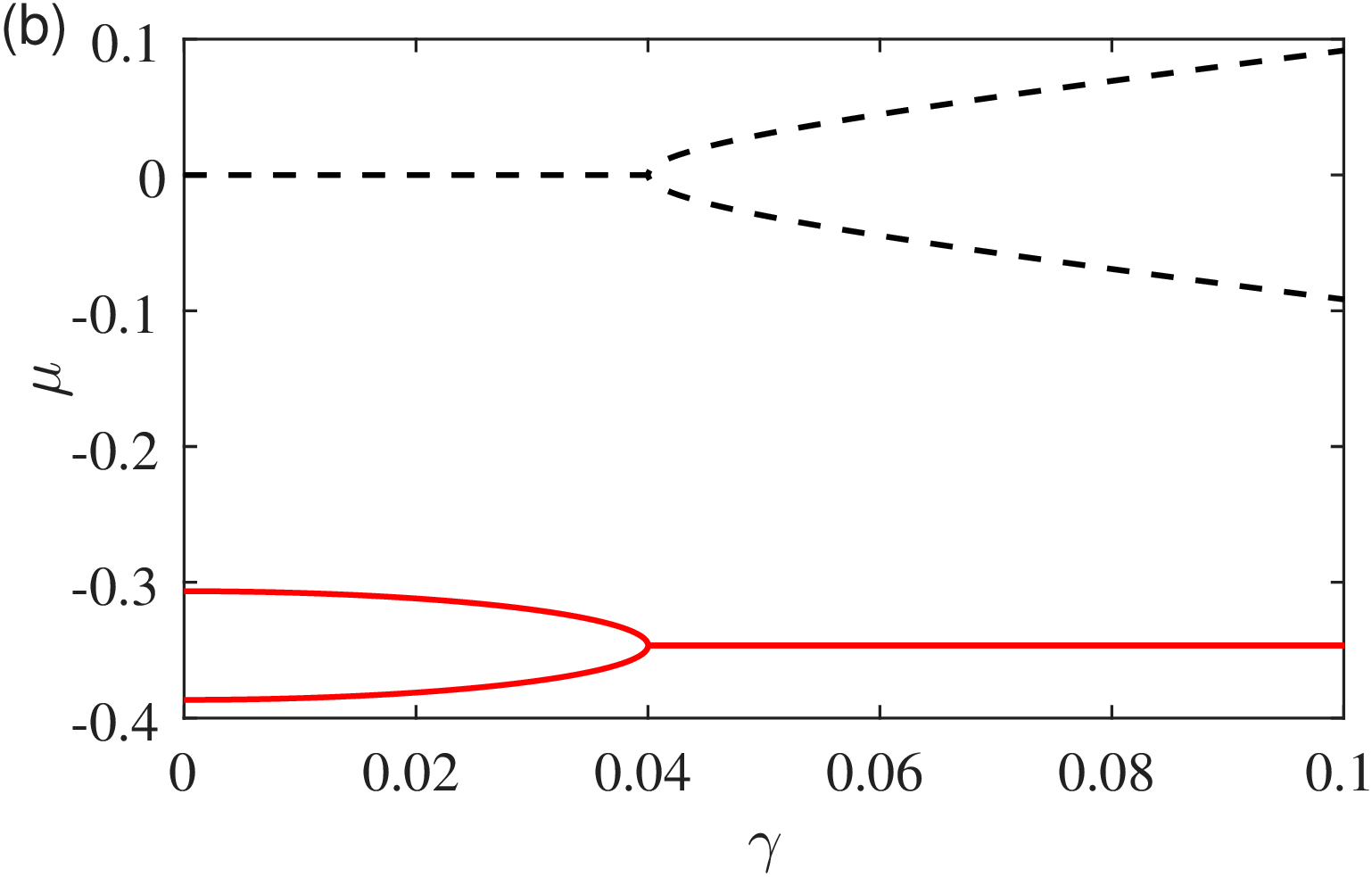}
  \includegraphics[width=4.3 cm]{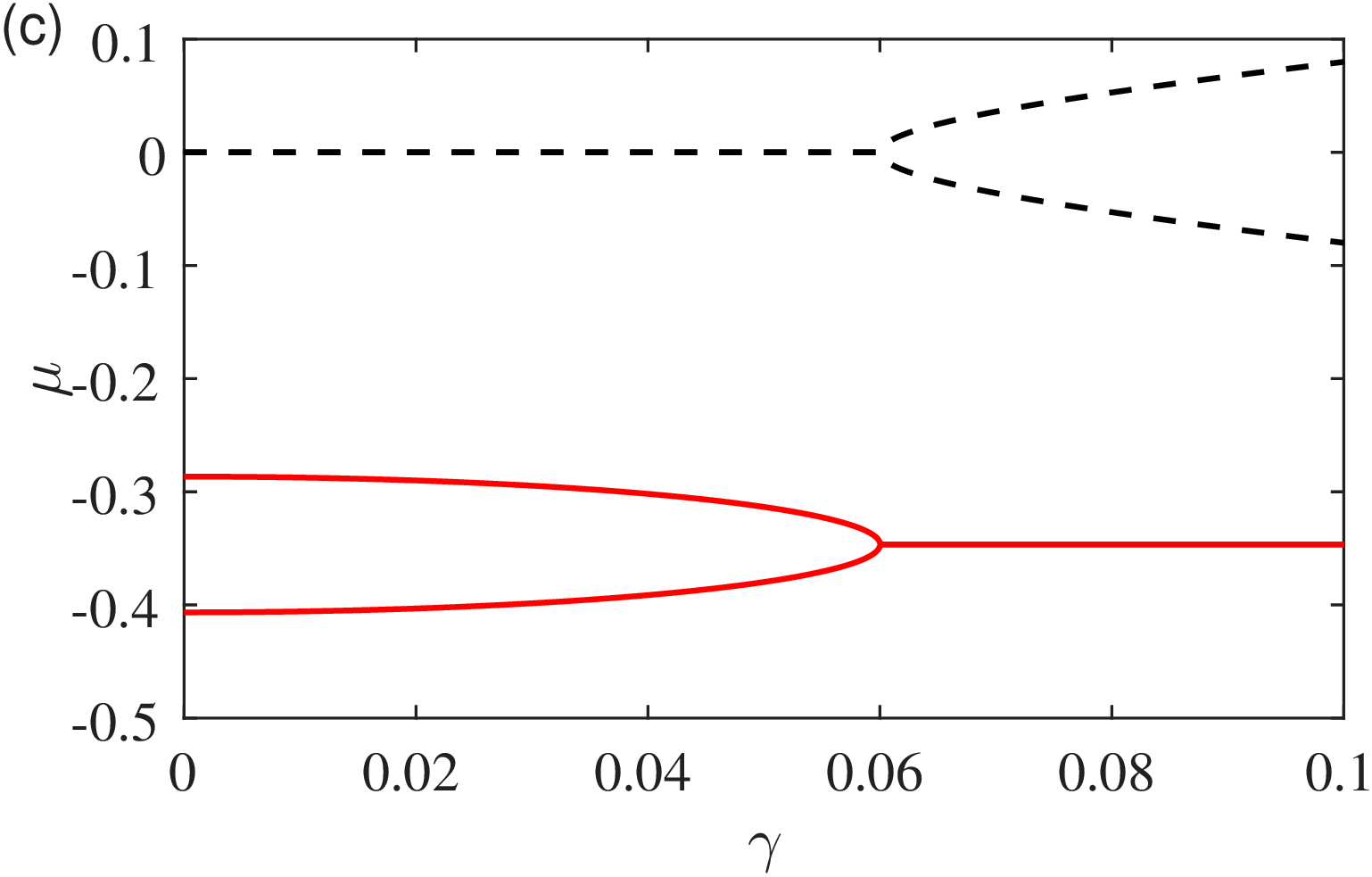}}
\caption{The dependence of the chemical potential $\mu$ on the gain-loss parameter $\gamma$ for different values of the tunneling parameter $K$: (a) $K=0.02$, (b) $K=0.04$, and (c) $K=0.06$. The solid red and dashed black lines correspond to the real and imaginary parts of Eq.~(\ref{mu}), respectively. The upper and lower branches correspond to the plus and minus signs, respectively. Coincident branches appear as a single line. The imaginary parts are zero for $|\gamma|\leq K$ and have opposite signs for $|\gamma|>K$, where the plot shows a formal fixed-density continuation. The parameters $g=1$ and $n=1$ are fixed in all panels.
}
\label{fig1}
\end{figure}

For a homogeneous BEC, the spatial derivative terms in Eq.~(\ref{sys1}) can be neglected,
\begin{eqnarray} \label{sys2}
   &iu_t = g\ln(|u|^2) |u|^2 u - K v + i\gamma u, 
\nonumber \\
&iv_t =g\ln(|v|^2)|v|^2 v - K u - i\gamma v. 
\end{eqnarray}
Using the representation $u(v)=u_0(v_0)\exp(-i\mu t)$, we obtain the stationary system
\begin{eqnarray} \label{sys4}
   &\mu u_0 = g\ln(|u_0|^2) |u_0|^2 u_0 - K v_0 + i\gamma u_0, 
\nonumber \\
&\mu v_0 =g\ln(|v_0|^2)|v_0|^2 v_0 - K u_0 - i\gamma v_0. 
\end{eqnarray}
For equal densities in the two cores, the system has an analytical solution for the chemical potential $\mu$. For $|\gamma|\leq K$, we obtain
\begin{equation} \label{mu}
\mu = g\ln(\frac{n}{2})\frac{n}{2} \pm \sqrt{K^2 -\gamma^2},
\end{equation}
where $n$ is the total BEC density. Figure~\ref{fig1} shows how the chemical potential depends on the gain-loss parameter. The two real balanced-state branches coalesce at $|\gamma|=K$. The minus (plus) sign in Eq.~(\ref{mu}) corresponds to the phase $\theta_+$ ($\theta_-$). For $|\gamma|>K$, the plotted complex values are a formal continuation of Eq.~(\ref{mu}) at fixed density. They do not describe exact fixed-profile nonlinear solutions, since exponential growth or decay changes the density-dependent interaction. A suitable relative phase enables tunneling to compensate for gain and loss, provided that the gain-loss strength does not exceed the tunneling coupling.

The spatially uniform functions $u(t)$ and $v(t)$ in Eq. (\ref{sys2}) can be represented in amplitude-phase form:
\begin{equation} \label{pw}
u(t)=\sqrt{n_1(t)}e^{i\theta_1(t)}, v(t)=\sqrt{n_2(t)}e^{i\theta_2(t)},
\end{equation}
where $n_{1,2}$ denote the particle densities and $\theta_{1,2}$ the corresponding phases.
Substituting Eq.~(\ref{pw}) into Eq.~(\ref{sys2}), we obtain the following system of equations:
\begin{eqnarray} \label{sys3}
&Z_t=2 K \sqrt{1-Z^2}\sin(\theta) +2\gamma (1-Z^2), \\
\nonumber
&\theta_t =\frac{gn}{2} \left[(1-Z) \ln(\frac{n(1-Z)}{2})-(1+Z) \ln(\frac{n(1+Z)}{2}) \right] -\frac{2 K Z}{\sqrt{1-Z^2}}\cos(\theta), \\
\nonumber
& n_t=2\gamma n Z,
 \end{eqnarray}
where $Z=(N_1-N_2)/N$ is the population imbalance, $N_i=n_i\int dx\,dy$ $(i=1,2)$ are the numbers of particles in the first and second traps, respectively, $N=N_1+N_2$ is the total number of particles, $\theta=\theta_1-\theta_2$ is the relative phase, and $n=n_1+n_2$ is the total density. The amplitude-phase equations are valid for $|Z|<1$ and $n>0$. At $|Z|=1$, the relative phase is undefined, and Eq.~(\ref{sys2}) should be used.

\subsection{Bifurcation}
\label{subBif}

 We first determine the stationary points of Eq.~(\ref{sys3}). For $\gamma=0$, the balanced stationary points are given by $Z_s=0$, $\theta_s=\pi k$ ($k \in \mathbb{Z}$). Additional asymmetric stationary states satisfying $0<|Z_s|<1$, $\sin\theta_s=0$, and $\theta_t=0$ can also exist, as discussed in Ref.~\cite{Otajonov2026}. In the present work, we focus on $0<|\gamma|\leq K$. The conditions $n_t=0$ and $n_s>0$ require $Z_s=0$. The stationary phases are therefore $\theta_s=\theta_{\pm}$, where $\theta_+=-\arcsin(\gamma/K)$, $\theta_-=\pi+\arcsin(\gamma/K)$, and $n_s$ can take any positive value. Thus, we obtain a continuous family of stationary points parametrized by $n_s$. We determine the transverse linear spectrum of this family. 

The Jacobian matrix $J$ of Eq.~(\ref{sys3}), evaluated at $(0,\theta_s,n_s)$, is given by
\begin{equation}
J=
\begin{pmatrix}
0 & 2K\sigma_{\pm} & 0 \\
F(n_s) & 0 & 0 \\
2\gamma n_s & 0 & 0
\end{pmatrix}.
\end{equation}
where $\sigma _{\pm} = \cos {\theta_s}=\pm \sqrt{1-\gamma^2/K^2}$, $F(n_s)=-gn_s(1+\ln ({n_s/2}))-2K\sigma_{\pm}$. For $|\gamma|<K$, the two phases are distinct. 
%This condition permits balanced stationary states but does not guarantee their stability. 
By solving the characteristic equation $\det(J-\lambda I)=0$, we obtain the following eigenvalues: $\lambda_1=0$ and $\lambda_{2,3}=\pm\sqrt{2K\sigma_{\pm}F(n_s)}$. The zero eigenvalue reflects the continuous family parametrized by $n_s$. If the expression under the square root is positive, the stationary family is transversely of saddle type. If it is negative, the transverse eigenvalues are purely imaginary (center type in the linear approximation). For $|\gamma|<K$, setting $F(n_s)=0$ determines the critical density at which the transverse eigenvalue pair vanishes:

\begin{equation} \label{bif}
n_b=-\frac{2K\sigma_{\pm}}{gW_k(-\frac{K\sigma_{\pm}e}{g})},
\end{equation}
where $W_k$ denotes the Lambert $W$ function. For real arguments, the principal branch $W_0(x)$ exists for $x\geq-1/e$, whereas the branch $W_{-1}(x)$ exists for $-1/e\leq x<0$. Thus, for the stationary phase $\theta_+$, Eq.~(\ref{bif}) yields two distinct real critical densities corresponding to the $W_0$ and $W_{-1}$ branches when $0<\sqrt{K^2-\gamma^2}<g/e^2$. These two branches merge at $\sqrt{K^2-\gamma^2}=g/e^2$, corresponding to the critical density $n_b=2/e^2$. For $\sqrt{K^2-\gamma^2}>g/e^2$, no real critical density exists for the $\theta_+$ phase. In contrast, for the stationary phase $\theta_-$, the argument of the Lambert $W$ function is positive, and only the principal branch $W_0$ yields a real critical density~\cite{Otajonov2026}.

\begin{figure}[htbp]
\centerline{ \includegraphics[width=4.5 cm]{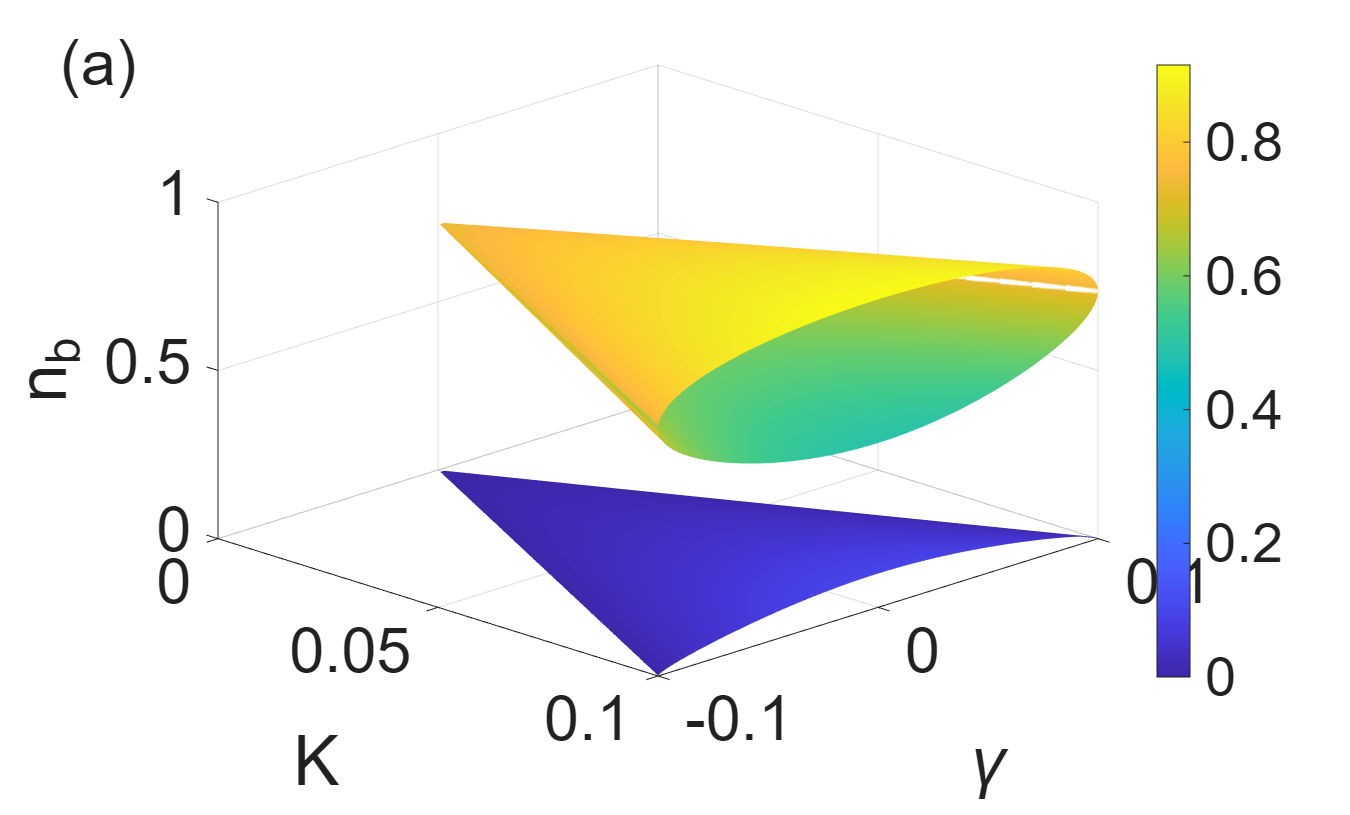}  
\includegraphics[width=4.2 cm]{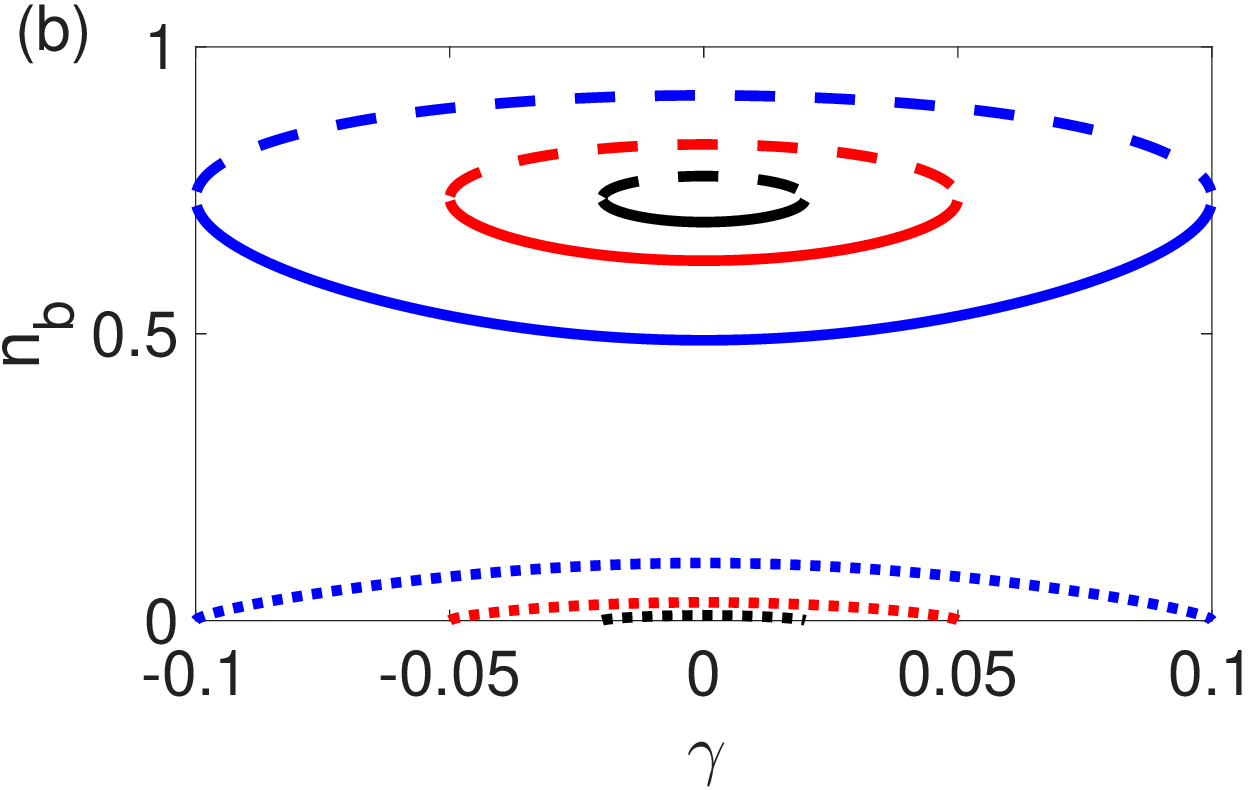}
\includegraphics[width=4.2 cm]{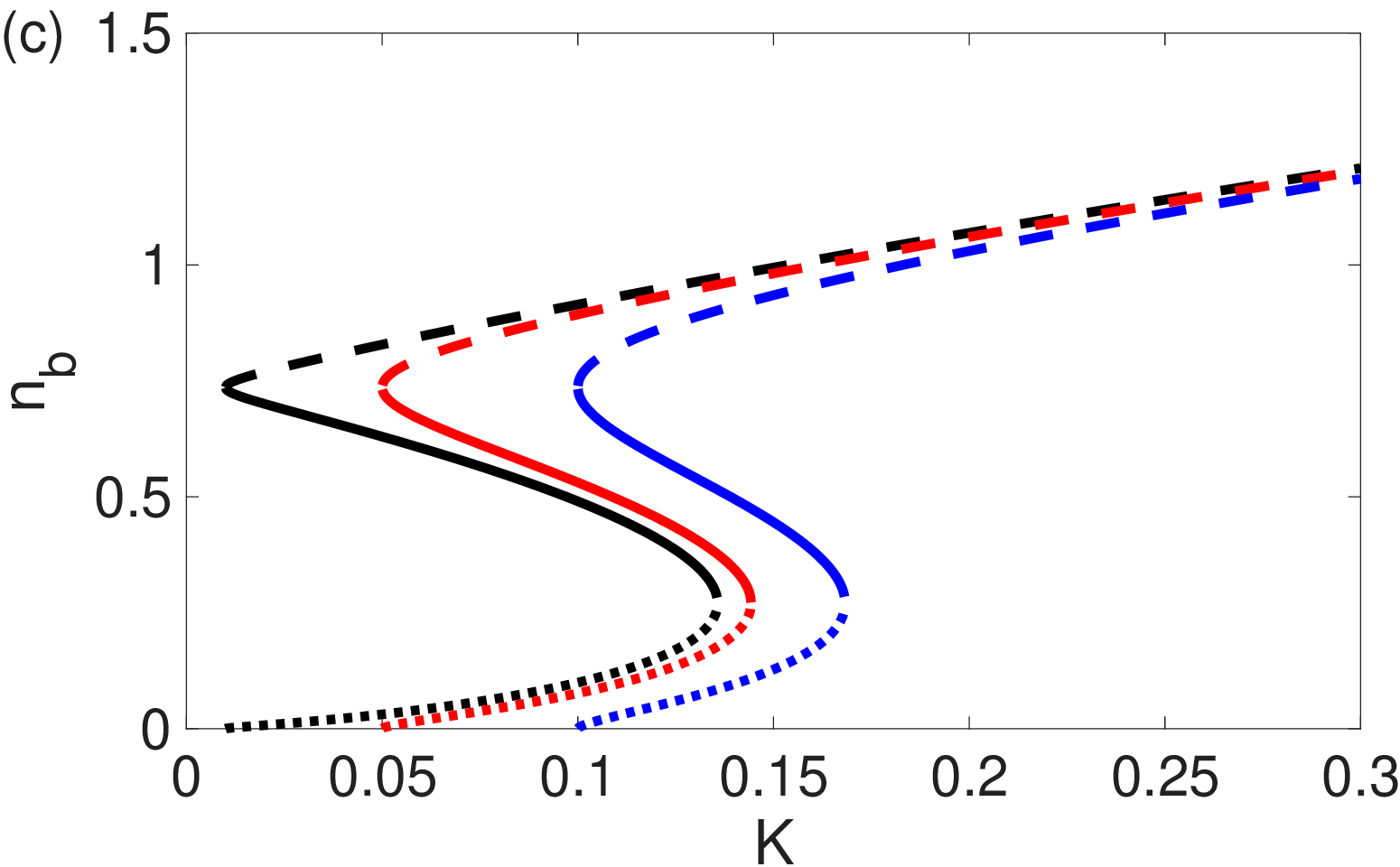}}
\caption{
(a) 3D plot of the critical atomic density $n_b$ from Eq.~(\ref{bif}) as a function of the tunneling parameter $K$ and the gain-loss parameter $\gamma$. The cone-like surface is generated by the principal Lambert function $W_0$: its upper convex branch corresponds to $\sigma_-$ ($\theta_-$), while its lower concave branch corresponds to $\sigma_+$ ($\theta_+$). The lower blue surface is generated by the $W_{-1}$ branch and corresponds to $\sigma_+$ ($\theta_+$). The color bar gives $n_b$. (b) Cross sections for constant $K=0.02$ (black), $0.05$ (red), and $0.10$ (blue). (c) Cross sections for constant $\gamma=0.01$ (black), $0.05$ (red), and $0.10$ (blue). In panels (b) and (c), dashed lines denote the upper $W_0$ branch, solid lines the lower $W_0$ branch, and dotted lines the $W_{-1}$ branch. Here, $g=1$ in all panels.
}
\label{fig2}
\end{figure}

Figure~\ref{fig2}(a) shows how the critical atomic density $n_b$ varies with the tunneling parameter $K$ and the gain-loss parameter $\gamma$, forming a diagram of transverse linear stability boundaries. In the limit $\sqrt{K^2-\gamma^2}\to0^+$, the upper and lower $W_0$ critical-density branches approach $n_b=2/e$, whereas the $W_{-1}$ branch approaches $n_b=0$. At $|\gamma|=K$, these are limiting values, since Eq.~(\ref{bif}) does not define ordinary transverse oscillation thresholds. For $|\gamma|>K$, $\sigma_{\pm}$ becomes imaginary, and neither balanced stationary phase exists. Both stationary phases $\theta_{\pm}$ have a purely imaginary transverse eigenvalue pair in two distinct regions: between the two $W_0$ surfaces and below the $W_{-1}$ surface. In these regions, small-amplitude JOs are supported within the linear approximation. Above the upper $W_0$ surface, small-amplitude transverse JOs are predicted only for the stationary phase $\theta_+$. In contrast, between the lower $W_0$ surface and the $W_{-1}$ surface, they are predicted only for the stationary phase $\theta_-$. At the critical-density boundaries, the transverse eigenvalues vanish, and the linearized solutions can exhibit secular growth rather than ordinary oscillations. At $|\gamma|=K$, the two stationary phases also coalesce, all three eigenvalues of $J$ vanish, and secular growth is again possible. Equation~(\ref{bif}) describes spectral boundaries. For nonzero $\gamma$, stationary asymmetric populations cannot emerge because $n_t=0$ requires $Z_s=0$.

Figure \ref{fig2}(b) shows the cross sections of panel (a) for three constant values of the tunneling parameter, namely $K=0.02$ (black), $K=0.05$ (red), and $K=0.10$ (blue). Figure \ref{fig2}(c) illustrates the cross sections of panel (a) for three constant values of the gain-loss parameter, $\gamma=0.01$ (black), $\gamma=0.05$ (red), and $\gamma=0.10$ (blue). Panel (c) extends the curves to larger $K$ values. As $K$ increases, the lower concave $W_0$ branch merges with the $W_{-1}$ branch at $\sqrt{K^2-\gamma^2}=g/e^2$ and $n_b=2/e^2$, whereas the upper convex branch continues to increase. The two $\theta_+$ thresholds are real and distinct only for $0<\sqrt{K^2-\gamma^2}<g/e^2$. Once these thresholds merge and disappear as $K$ increases, only the $\theta_-$ threshold remains. Below this threshold, both phases support transverse linear oscillations, whereas above it only the $\theta_+$ phase does.

\begin{figure}[htbp]
 \centerline{ \includegraphics[width=4.3 cm]{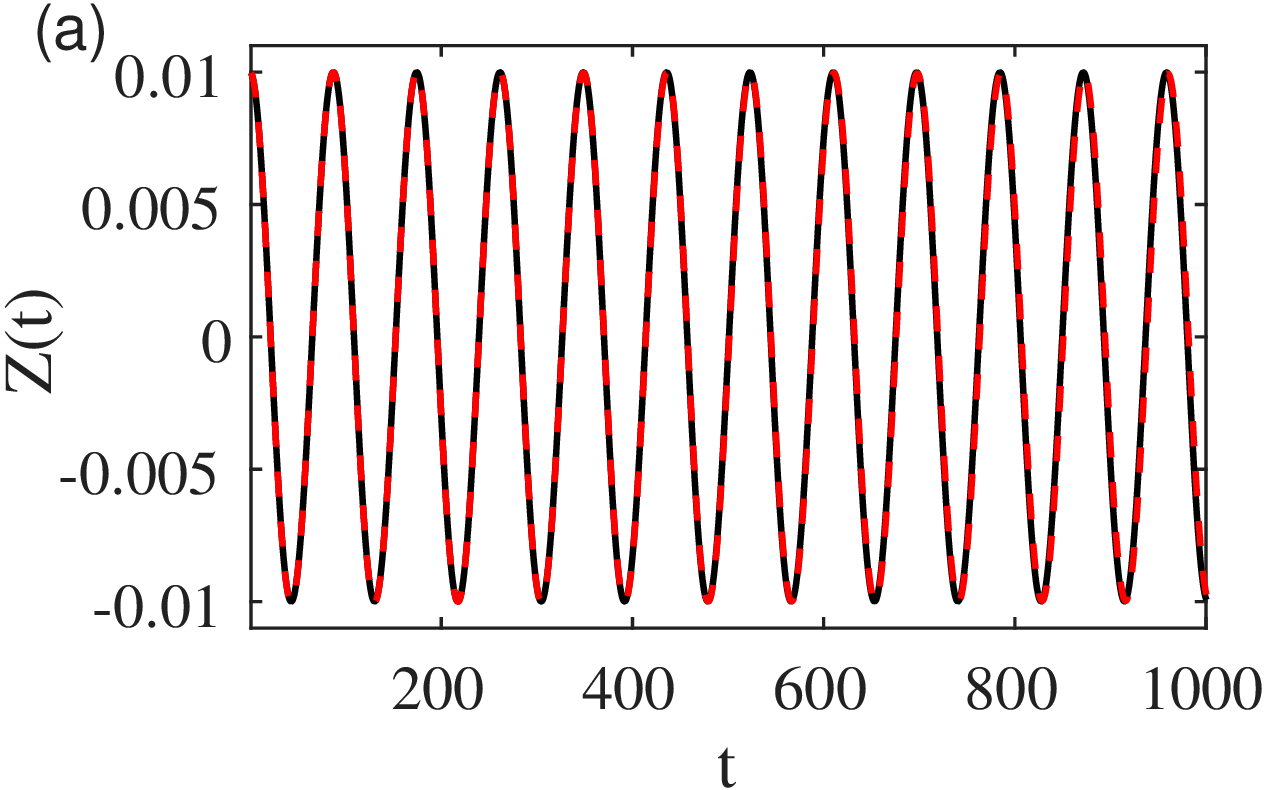}  
\includegraphics[width=4.3 cm]{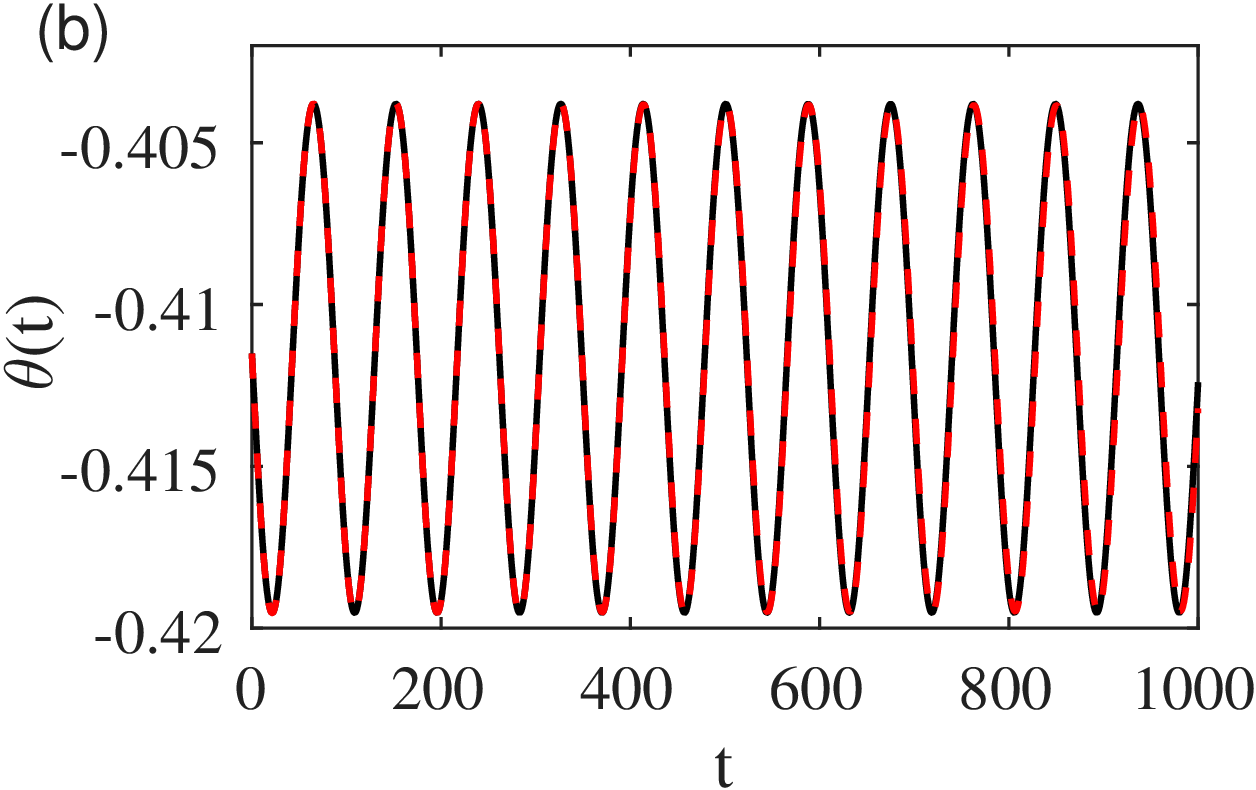} 
\includegraphics[width=4.3 cm]{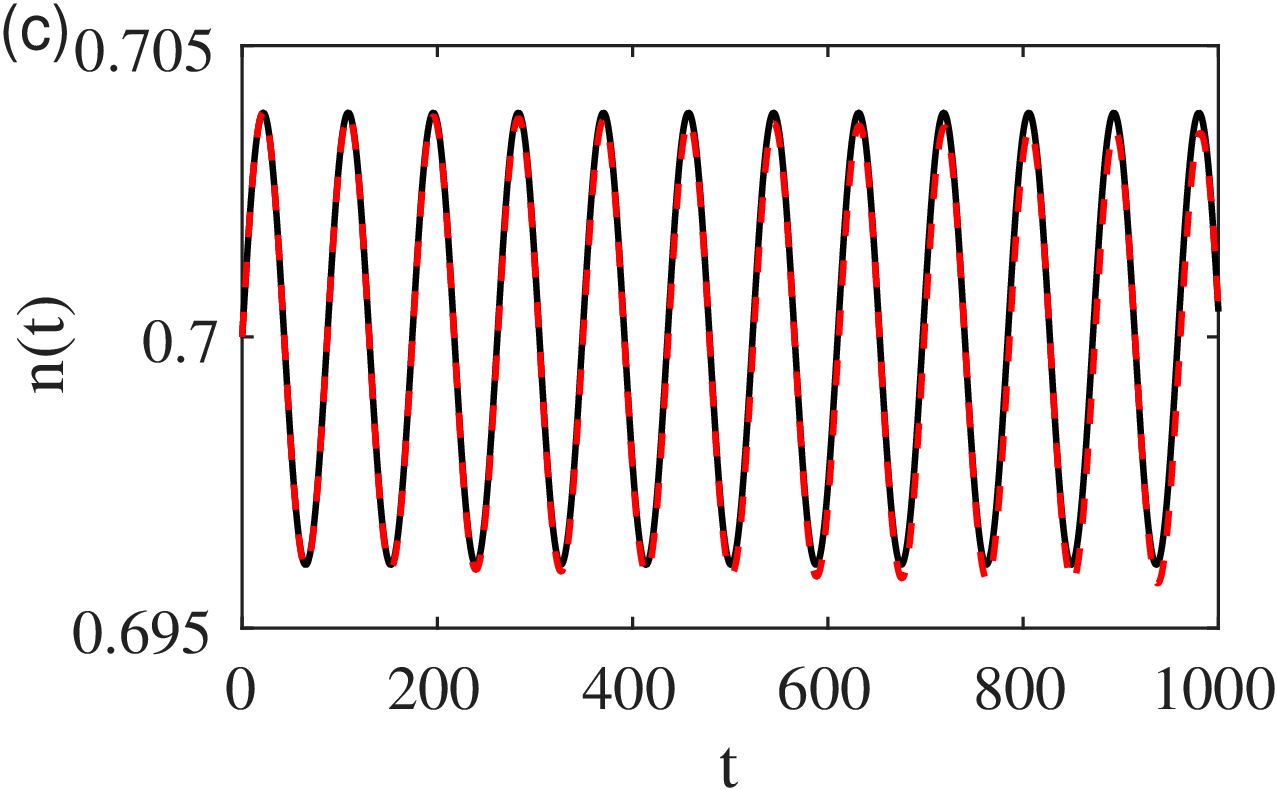}}
\caption{The time evolution of the relative imbalance $Z(t)$ (a), the relative phase $\theta(t)$ (b), and the atomic density $n(t)$ (c) is shown for a point inside the cone-like surface ($n(0)=0.7$, $\gamma=0.02$, $K=0.05$). In all panels, the solid black lines represent numerical solutions of the reduced system, Eq.~(\ref{sys3}), while the dashed red lines correspond to direct numerical solutions of the original system, Eq.~(\ref{sys2}). Here, $Z(0)=0.01$, $\theta(0)=\theta_+=-\arcsin(\gamma/K)$, and $g=1$.}
\label{fig3}
\end{figure}

To check the analytical predictions and explore the dynamics beyond the oscillatory regions, we numerically solved both the reduced system in Eq.~(\ref{sys3}) and the original system in Eq.~(\ref{sys2}). We first chose parameters within the cone-like surface and observed JOs for both initial phases $\theta(0)=\theta_{\pm}$. Numerical results in the other oscillatory regions were also consistent with the analytical predictions. Figure~\ref{fig3} shows JOs for the initial phase $\theta_+$ at a point inside the cone-like surface. The three panels show bounded oscillations of $Z$, $\theta$, and $n$ around the balanced state. The total density is time dependent because $n_t=2\gamma nZ$.

\begin{figure}[htbp]
  \centerline{ \includegraphics[width=4.3 cm]{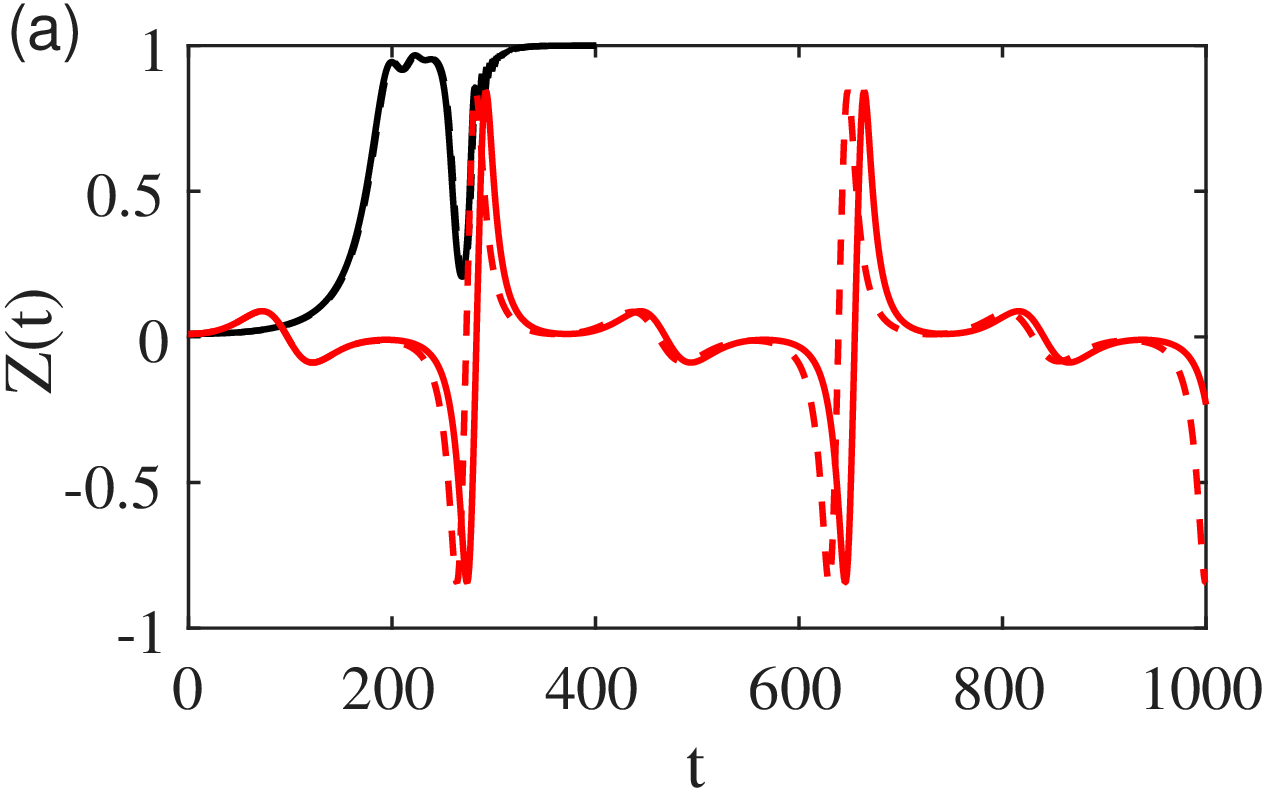}  
  \includegraphics[width=4.3 cm]{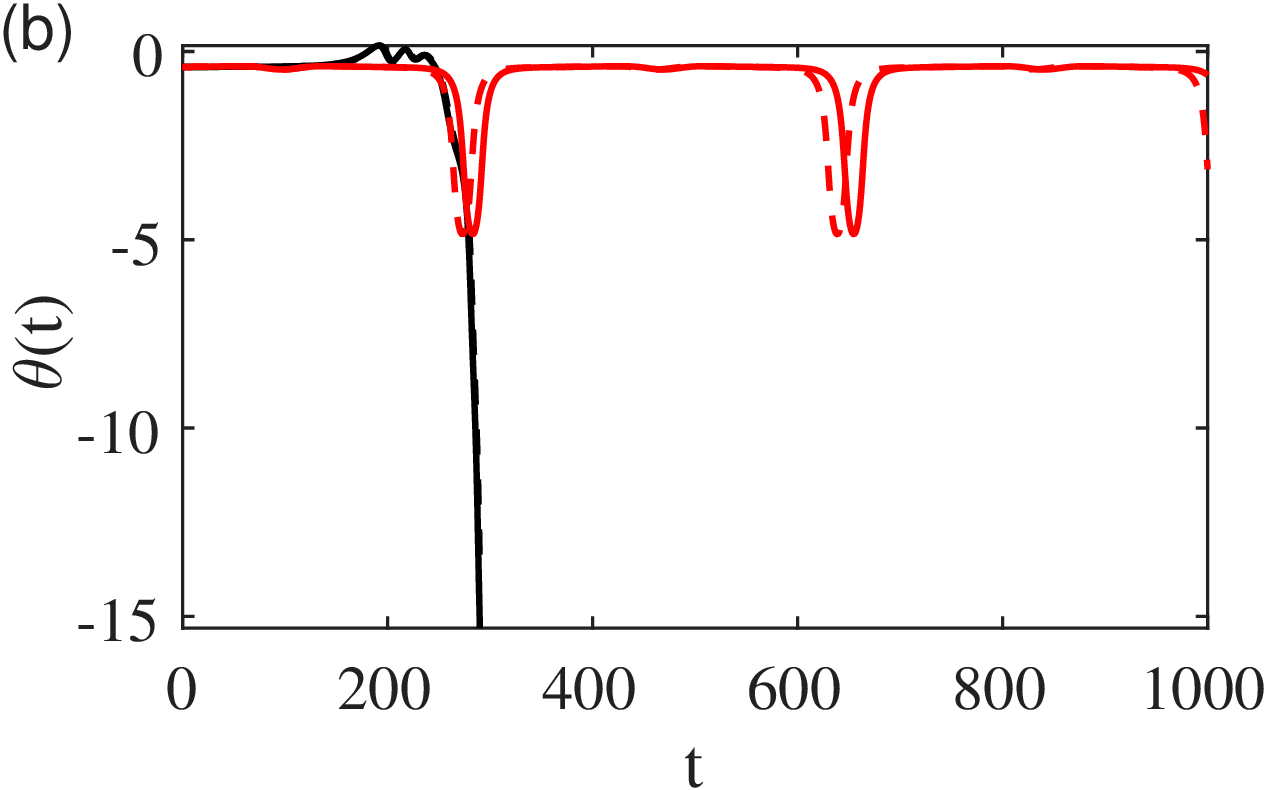} 
  \includegraphics[width=4.3 cm]{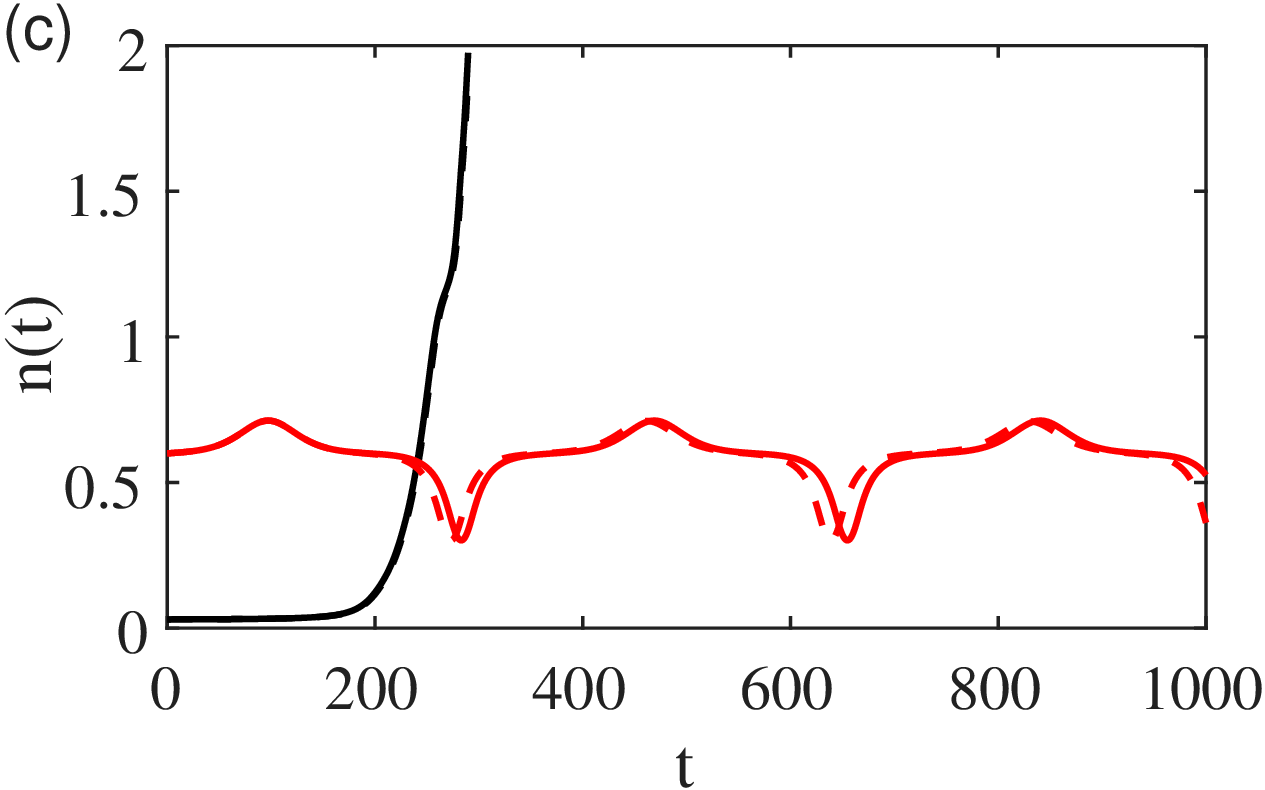}}
\caption{Time evolution of the relative imbalance $Z(t)$ (a), the relative phase $\theta(t)$ (b), and the atomic density $n(t)$ (c). In all panels, the solid lines represent numerical solutions of Eq.~(\ref{sys3}), while the dashed lines correspond to direct numerical solutions of Eq.~(\ref{sys2}). In all panels, the black curves are plotted for $n(0)=0.03$, whereas the red curves correspond to $n(0)=0.6$. The remaining parameters are the same for all panels: $\theta(0)=-\arcsin(\gamma/K)$, $Z(0)=0.01$, $g=1$, $\gamma=0.02$, and $K=0.05$. }
\label{fig4}
\end{figure}

We next consider initial densities in the region where the balanced state is unstable to spatially uniform transverse perturbations. 
Equation~(\ref{bif}) gives two critical densities for the stationary phase $\theta_+$ at the parameters of Fig.~\ref{fig3}: $n_b\approx0.0281$ and $n_b\approx0.6372$ for $g=1$, $\gamma=0.02$, and $K=0.05$. The balanced stationary states with $n_s<0.0281$ or $n_s>0.6372$ are transversely of center type in the linear approximation, and JOs are observed for small perturbations in these regions. In contrast, the stationary states satisfying $0.0281<n_s<0.6372$ are transversely saddle-type. For initial conditions near such states, we observe the following two types of nonlinear dynamics (Fig.~\ref{fig4}):

(I) The population imbalance repeatedly changes sign (red line, $n(0)=0.6$), with sharp excursions separated by intervals of weaker population exchange (Fig.~\ref{fig4}(a)). These oscillations are strongly anharmonic and periodic. Equation~(\ref{sys3}) is reversible under $t\to -t$ and $Z\to -Z$, while $\theta$ and $n$ remain unchanged. By reversibility and uniqueness of the flow, a nonconstant trajectory that crosses the symmetry plane $Z=0$ at two distinct consecutive times is periodic. For the red trajectory, numerical integration yields consecutive crossings near $t=97.15$ and $t=283.01$, corresponding to a period of approximately $371.72$.

(II) The population becomes predominantly localized in the gain core, i.e., $Z(t)\rightarrow 1$ (black line, $n(0)=0.03$). In this case, the nearby balanced stationary state is transversely unstable, and $Z(t)$ moves away from zero and approaches 1 for the initial conditions considered. This dynamical localization occurs even though $|\gamma|<K$. It is accompanied by a running relative phase and increasing total density, as shown by the black curves in panels (b) and (c). It is therefore not a stationary self-trapped state.

Panels (b) and (c) of Fig.~\ref{fig4} show the evolution of the relative phase and atomic density for these two dynamical regimes. For $n(0)=0.6$, the red curves show phase excursions and density modulation accompanying the large population transfers in panel (a). The solid and dashed lines in all three panels are numerical solutions of Eqs.~(\ref{sys3}) and (\ref{sys2}), respectively. Their agreement provides a consistency check of the two equivalent descriptions and their numerical integration. For the $\theta_-$ phase, there is only one critical density, located at $n_b\approx0.8225$ for $g=1$, $\gamma=0.02$, and $K=0.05$. The stationary states with $n_s<0.8225$ are transversely of center type in the linear approximation, whereas those with $n_s>0.8225$ are of saddle type. For the initial conditions explored above this threshold, the second type of dynamics is observed, characterized by $Z(t)\rightarrow1$. We did not observe the first type of nonlinear dynamics for the $\theta_-$ initial conditions explored.

For the initial conditions considered, adding the $\mathcal{PT}$-symmetric gain-loss terms leads to either strongly anharmonic population exchange or localization with increasing total density, rather than the stationary asymmetric states possible in the conservative system. Varying the system parameters or the initial conditions determines which of the two dynamical regimes emerges.

\subsection{Josephson frequencies}
\label{Jfreq}

  For $|\gamma|<K$ and $\omega_\pm^2>0$, Eq.~(\ref{sys3}) gives the angular Josephson frequency of small transverse oscillations around a stationary state of density:
\begin{equation} \label{fr}
\omega_{\pm}=2K |\sigma_{\pm}|\sqrt{1+\frac{gn}{2K\sigma_{\pm}}\ln \left(\frac{en}{2} \right)}.
\end{equation}
\begin{figure}[htbp]
\centerline{ \includegraphics[width=4.3 cm]{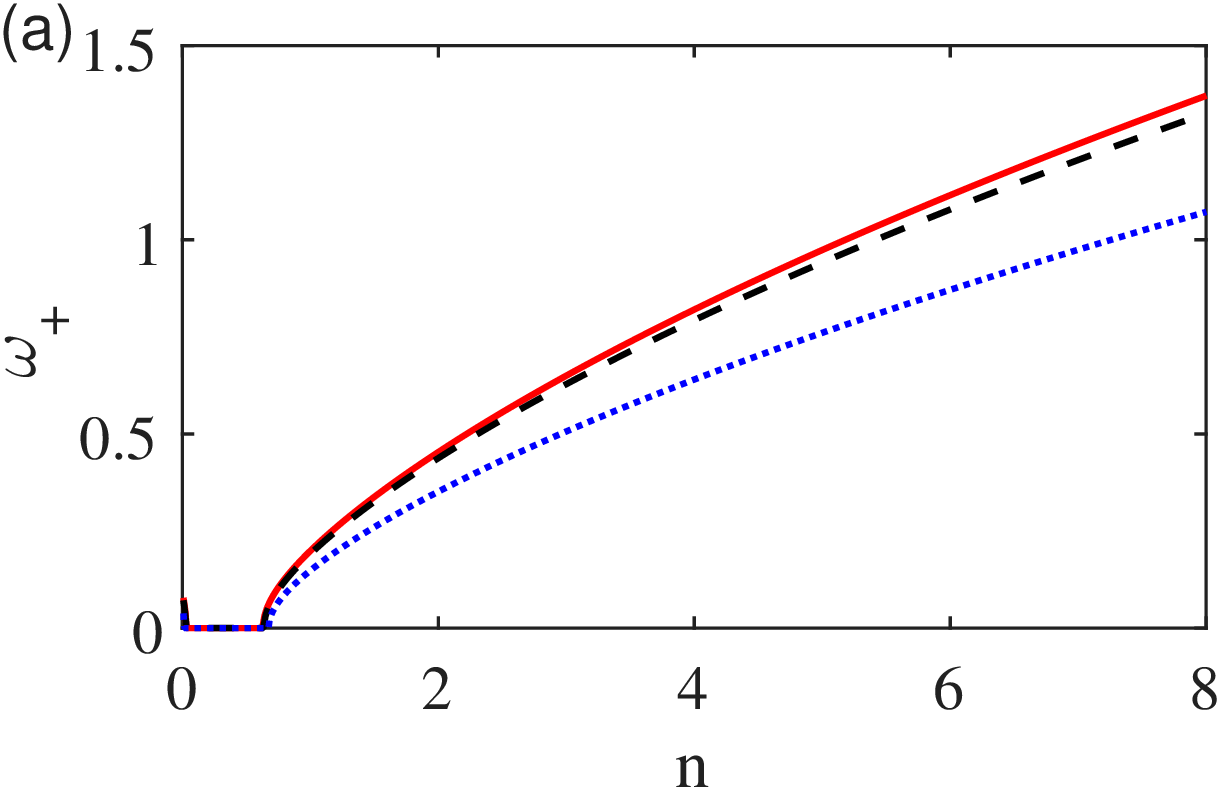}  
\includegraphics[width=4.3 cm]{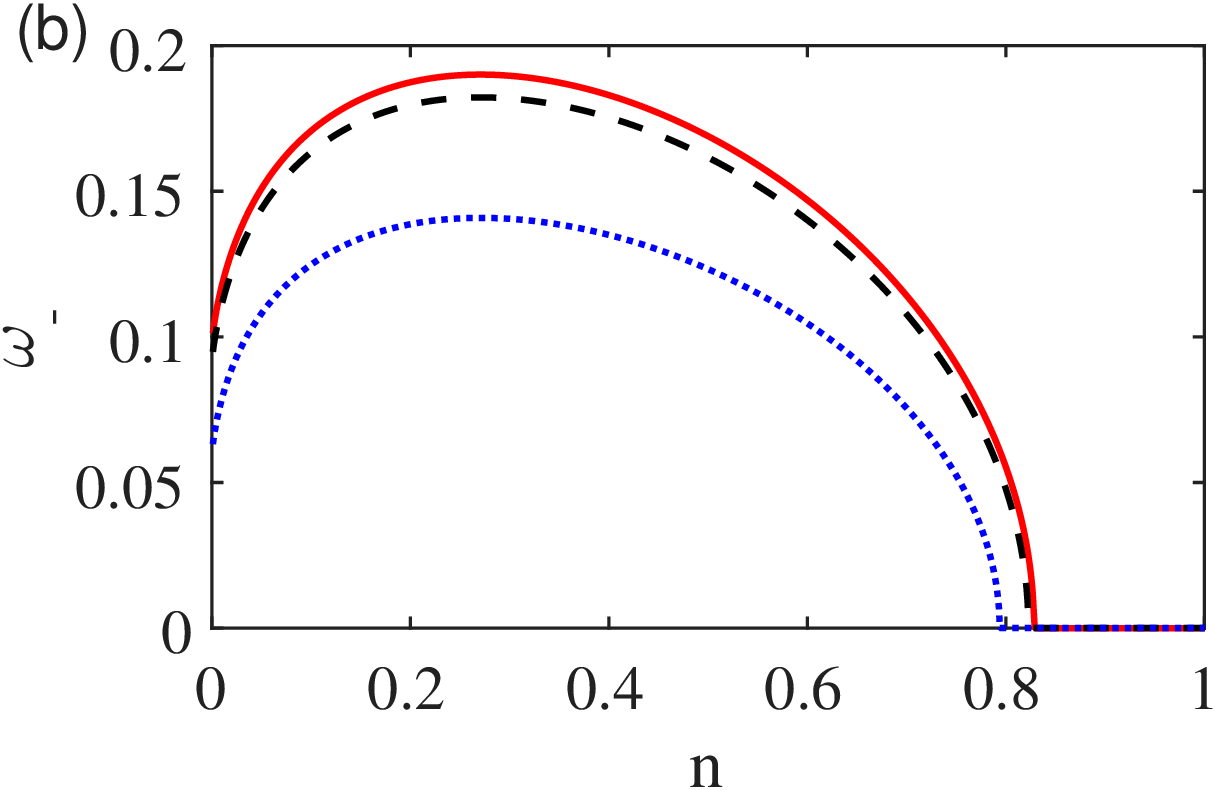} 
\includegraphics[width=4.3 cm]{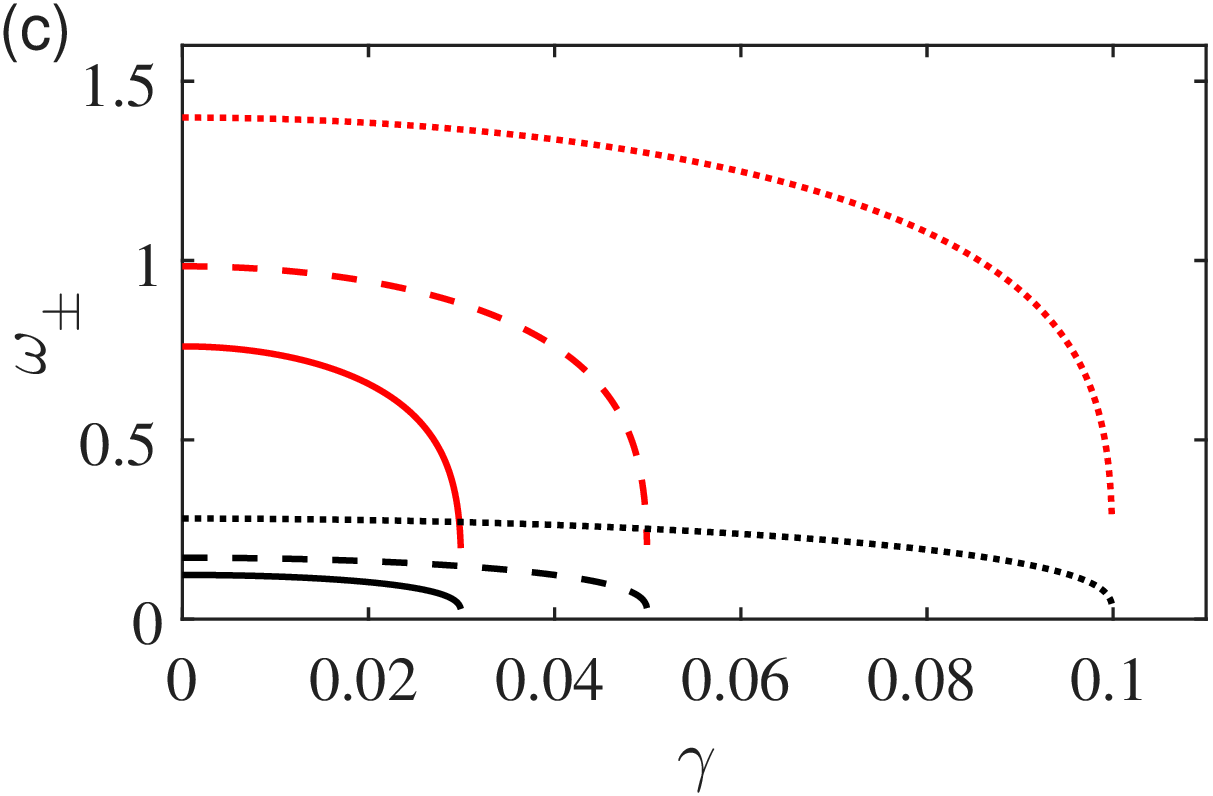}}
\caption{
The Josephson frequencies obtained from Eq.~(\ref{fr}) are shown. Panels (a) and (b) show the dependence of $\omega_+$ and $\omega_-$, respectively, on the atomic density $n$ for different values of the gain-loss parameter: $\gamma=0.01$ (red solid lines), $\gamma=0.02$ (black dashed lines), and $\gamma=0.04$ (blue dotted lines). In panels (a) and (b), the tunneling parameter is fixed at $K=0.05$. Panel (c) shows the dependence of the Josephson frequencies on the gain-loss parameter for different tunneling parameters: $K=0.03$ (solid lines), $K=0.05$ (dashed lines), and $K=0.1$ (dotted lines). In panel (c), the red curves correspond to $\omega_+$ at $n=5$ and the black curves to $\omega_-$ at $n=0.5$. Intervals with $\omega_{\pm}^2<0$ correspond to exponential instability. Any zero-level segments in these intervals do not represent zero-frequency JOs. In all panels, the quantum fluctuation parameter is fixed at $g=1$.
}
\label{fig5}
\end{figure}

Figure~\ref{fig5}(a) illustrates the dependence of the Josephson frequency $\omega_+$ on the atomic density $n$ for different values of the gain-loss parameter: $\gamma=0.01$ (red solid lines), $\gamma=0.02$ (black dashed lines), and $\gamma=0.04$ (blue dotted lines). As the gain-loss parameter increases, the Josephson frequency decreases. A region is also observed in which the plotted frequency appears to vanish. In this region, the Josephson frequency is instead imaginary, indicating exponential growth of perturbations around the stationary state. The boundaries coincide with the critical densities obtained from Eq.~(\ref{bif}). For the black dashed curve with $\gamma=0.02$, they are $n_b\approx0.0281$ and $n_b\approx0.6372$. The dependence of the Josephson frequency $\omega_-$ on the atomic density $n$ for the same values of the gain-loss parameter is presented in Fig.~\ref{fig5}(b). For the $\theta_-$ phase, small-amplitude JOs cease to exist when the atomic density exceeds the corresponding critical density. For $\gamma=0.02$, this density is $n_b\approx0.8225$, as determined from Eq.~(\ref{bif}).

Figure~\ref{fig5}(c) depicts the Josephson frequencies $\omega_{\pm}$ as functions of the gain-loss parameter for different values of the tunneling parameter: $K=0.03$ (solid lines), $K=0.05$ (dashed lines), and $K=0.1$ (dotted lines). The Josephson frequencies increase with increasing tunneling strength, whereas increasing the gain-loss parameter suppresses them. For the densities and branches plotted in panel (c), the real Josephson frequencies tend to zero as $\gamma\to K$ from below. Equation~(\ref{fr}) is not applicable as an ordinary oscillation frequency at the degenerate endpoint.
\begin{figure}[htbp]
  \centerline{ \includegraphics[width=5 cm]{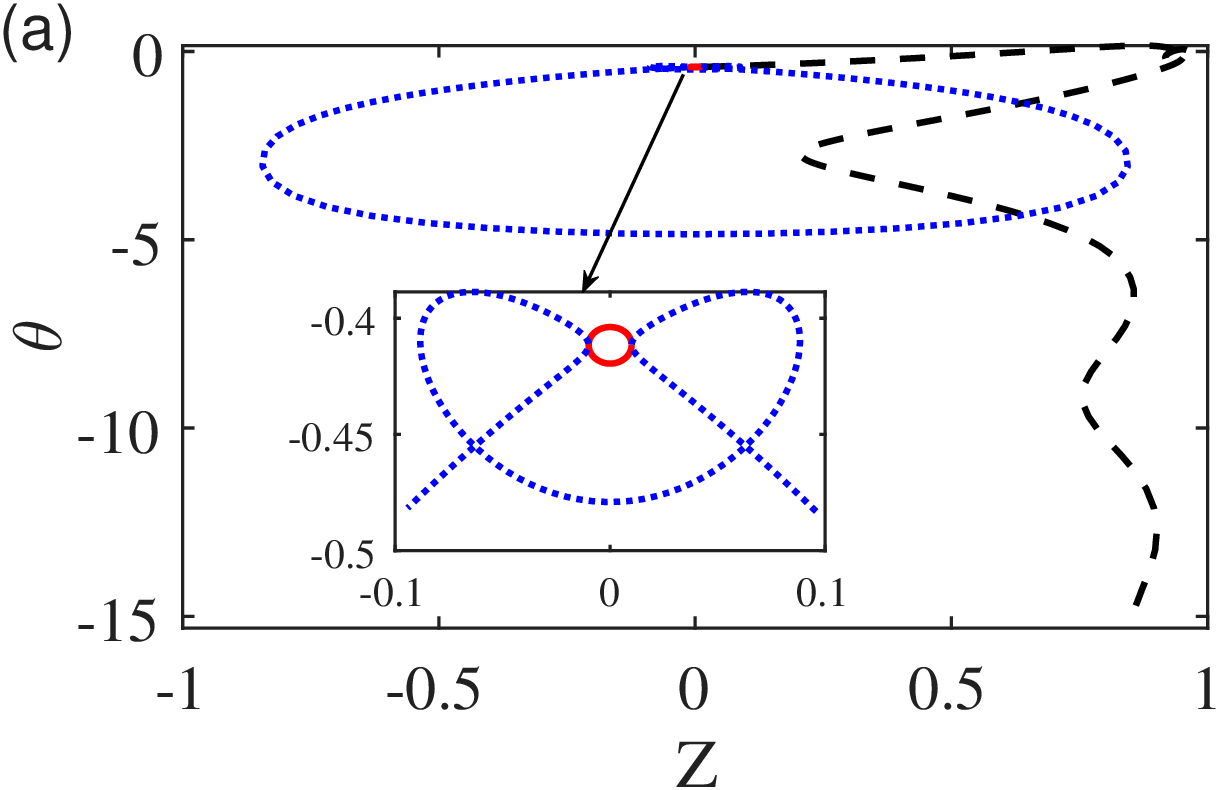}  
  \includegraphics[width=5 cm]{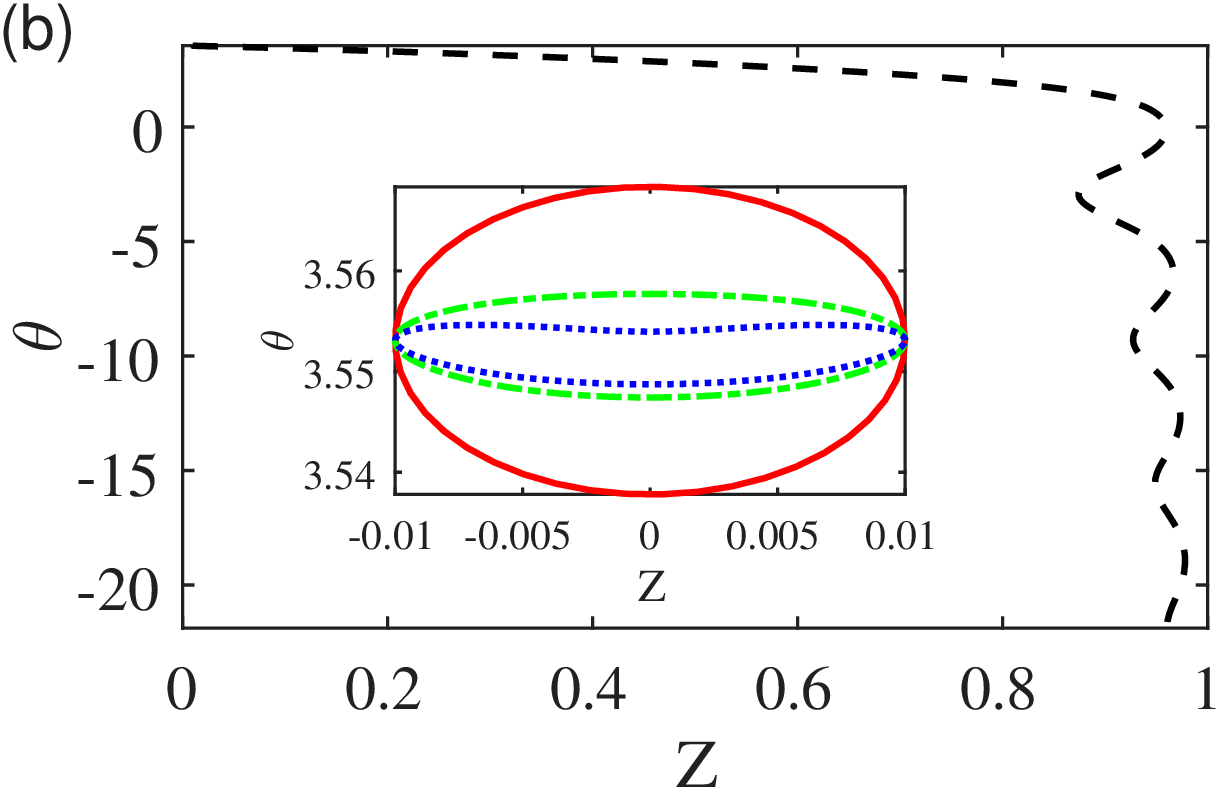} }
\caption{
Projections of the trajectories in $(Z,\theta,n)$ onto the $(Z,\theta)$ plane. (a) Phase portraits for the initial phase $\theta_+$ are shown for different values of the initial atomic density: $n(0)=0.03$ (black dashed line), $n(0)=0.6$ (blue dotted line), and $n(0)=0.7$ (red solid line). (b) Phase portraits for the initial phase $\theta_-$ are shown for different values of the initial atomic density: $n(0)=0.9$ (black dashed line), $n(0)=0.813$ (blue dotted line in the inset), $n(0)=0.8$ (green dash-dotted line in the inset), and $n(0)=0.6$ (red solid line in the inset). The insets enlarge the small excursions near $Z=0$. The arrow in panel (a) identifies the enlarged region. In both panels, $K=0.05$, $\gamma=0.02$, $Z(0)=0.01$, and $g=1$ are fixed for all curves.
}
\label{fig6}
\end{figure}

Figure~\ref{fig6}(a) presents the phase portrait corresponding to the initial phase $\theta_+$. As illustrated in the inset of Fig.~\ref{fig6}(a), for $n(0)=0.7$ (red solid line), the system exhibits regular JOs, consistent with the dynamics presented in Fig.~\ref{fig3}. At $n(0)=0.6$ (blue dotted line), the projected trajectory corresponds to the strongly anharmonic periodic oscillations of Fig.~\ref{fig4}, with a distortion near $Z=0$ (see the inset of Fig.~\ref{fig6}(a)). Since $n$ also varies, a closed projection alone does not establish periodicity of the full trajectory. In contrast, for $n(0)=0.03$ (black dashed line), JOs are absent. The imbalance approaches unity, $Z(t)\rightarrow1$, while the relative phase runs toward negative values. The dynamics in the latter two cases match those illustrated in Fig.~\ref{fig4}. The phase portrait for the initial phase $\theta_-$ is presented in Fig.~\ref{fig6}(b). For $n(0)=0.6$ (red solid line in the inset) and $n(0)=0.8$ (green dash-dotted line in the inset), nearly elliptical projected trajectories are formed, corresponding to small-amplitude JOs. At $n(0)=0.813$ (blue dotted line in the inset), the projected trajectory deforms as the initial density approaches the $\theta_-$ threshold, $n_b\approx0.8225$. For $n(0)=0.9$ (black dashed line), the unstable behavior discussed above emerges, characterized by $Z(t)\rightarrow1$ and a running relative phase toward negative values.

\section{Josephson oscillations of population between  quantum droplets} \label{JOs_droplet}
We now investigate JOs between spatially localized QDs using numerical simulations. We obtained the balanced stationary solutions of Eq.~(\ref{sys1}) using the accelerated imaginary-time evolution method (AITEM) \cite{Yang2008}, with the corresponding relative phase incorporated directly into the numerical procedure. We used 1024 grid points along each of the $x$ and $y$ directions, representing the two-dimensional fields $u$ and $v$ on a $1024\times1024$ grid. For $|\gamma|<K$, the relative phase allows the tunneling current to compensate for gain and loss \cite{Driben2011, Burlak2013}. The obtained stationary solutions have equal populations in both cores, $N_1=N_2=N/2$, and a common real, nodeless amplitude profile. These solutions can be represented as
\begin{equation*}
u=u_0\exp(i\theta_{\pm}/2), \qquad
v=v_0\exp(-i\theta_{\pm}/2), \qquad
u_0=v_0=\phi,\quad \phi\in\mathbb{R},
\end{equation*}
where $\theta_+=-\arcsin(\gamma/K)$ and
$\theta_-=\pi+\arcsin(\gamma/K)$.
The common profile satisfies
$\mu_0\phi=-\nabla^2\phi/2+g\phi^3\ln(\phi^2)$,
and the chemical potentials in the two branches are
$\mu_\pm=\mu_0-K\cos\theta_\pm$.
At fixed $N/2$ and $g$, the profile is the same for both
branches and is independent of $K$ and $\gamma$.
These stationary solutions have real chemical potentials.
\begin{figure}[htbp]
  \centerline{ \includegraphics[width=4.3 cm]{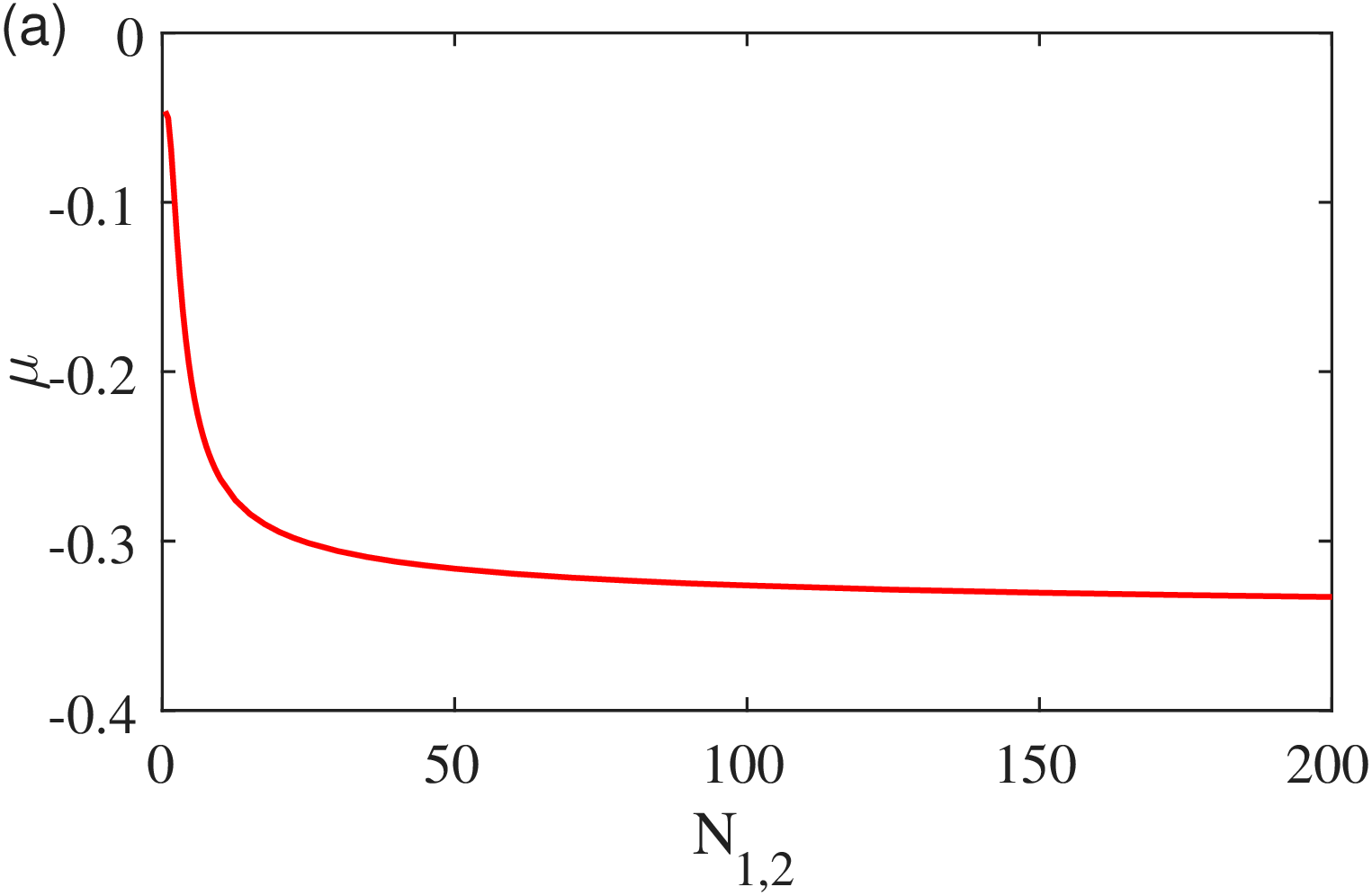}
\includegraphics[width=4.3 cm]{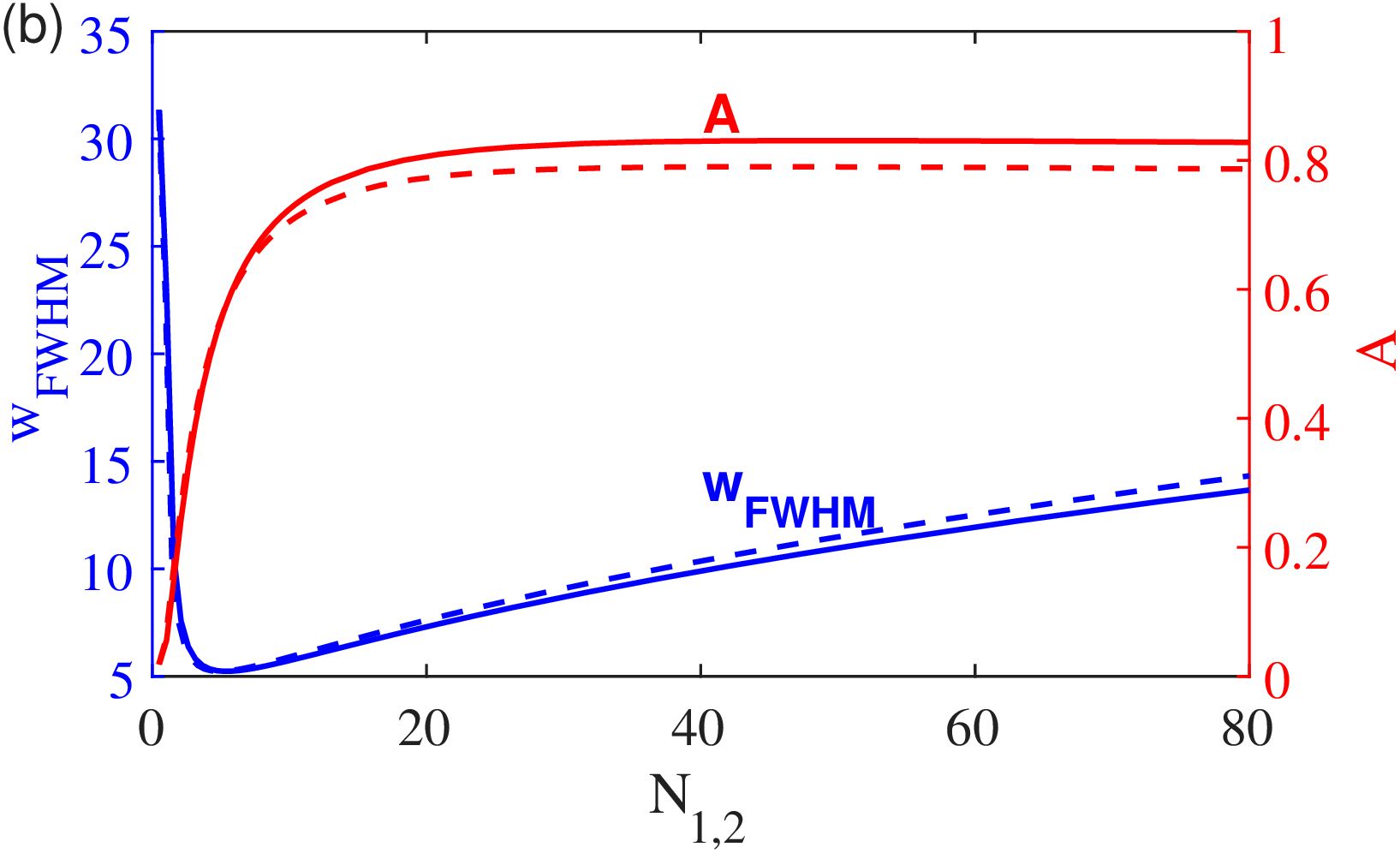}
\includegraphics[width=4.3 cm]{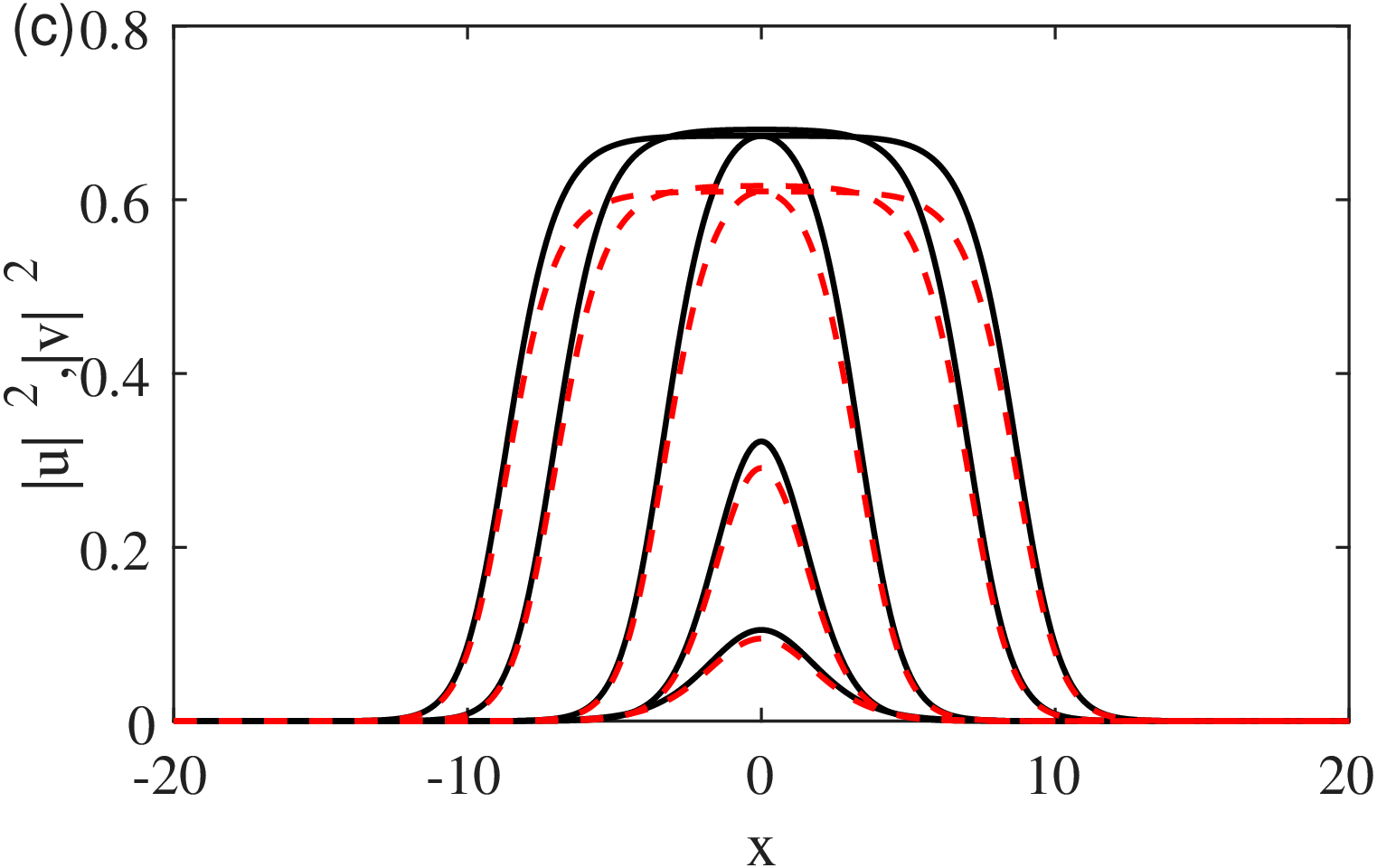}}
\caption{Dependence of the chemical potential $\mu$ (a) and the QD peak amplitude and full width at half maximum (FWHM) (b) on the atom number per core $N_{1,2}$. The red solid curve in panel (a) gives the chemical potential shared by the two cores of the equal-population $\theta_+$ stationary state. In panel (b), the red curves show the peak amplitude $A$ (right axis), and the blue curves show the FWHM (left axis). The solid and dashed curves correspond to the initially perturbed profiles $\sqrt{1.05}\,u_0$ and $\sqrt{0.95}\,v_0$, respectively. Panel (c) presents the central cross-sections of the initial QD densities along the $x$ direction for total atom numbers $N=5,10,50,200,300$. The black solid curves show $1.05|u_0(x,0)|^2$, and the red dashed curves show $0.95|v_0(x,0)|^2$. For each line style, the two profiles with lower peak densities correspond to $N=5$ and $10$, in order of increasing peak density. The three profiles with higher peak densities correspond to $N=50,200,300$, in order of increasing width. The parameters are $g=1$, $K=0.05$, $\gamma=0.02$, and $\theta(0)=\theta_+=-\arcsin(\gamma/K)$. The perturbed profiles in panels (b) and (c) have $Z(0)=0.05$.}
\label{fig7}
\end{figure}

Figure~\ref{fig7}(a) presents the chemical potential of stationary QDs calculated using AITEM. As the number of atoms increases, the chemical potential converges to a limiting value. In the large-norm limit, the equilibrium bulk density of the logarithmic model is $\rho_{\rm bulk}=e^{-1/2}$, corresponding to the amplitude $e^{-1/4}$.
Therefore, the chemical potentials approach $\mu_\pm\to-g/(2\sqrt{e})-K\cos\theta_\pm$.
For the $\theta_+$ branch depicted in Fig.~\ref{fig7}(a), this yields $\mu_+\to-0.3491$.

To initiate JOs, we introduce a small initial population imbalance $Z_0=Z(0)$ into the balanced stationary solutions $u_s(x,y)$ and $v_s(x,y)$, which already incorporate the corresponding relative phase. The initial conditions are specified as follows:
\begin{equation*}
u(x,y,0)=\sqrt{1+Z_0}\,u_s(x,y), \qquad
v(x,y,0)=\sqrt{1-Z_0}\,v_s(x,y).
\end{equation*}
The initial populations in the two cores are $N_1(0)=N(1+Z_0)/2$ and $N_2(0)=N(1-Z_0)/2$, respectively, while the initial total norm and relative phase remain unchanged. Here, we take $Z_0=0.05$. The resulting peak amplitudes and widths are shown as functions of $N/2$ in Fig.~\ref{fig7}(b). As the atom number increases, the peak amplitudes approach the limiting values $\sqrt{1+Z_0}\,e^{-1/4}$ and $\sqrt{1-Z_0}\,e^{-1/4}$, respectively. The width initially decreases and then increases as the QDs develop broad, uniform interiors. Multiplication by a constant changes the peak amplitude but leaves the FWHM of each initial profile unchanged. The transition to flat-top profiles is also visible in the central density cross-sections in Fig.~\ref{fig7}(c).

\begin{figure}[htbp]
  \centerline{ \includegraphics[width=4.3 cm]{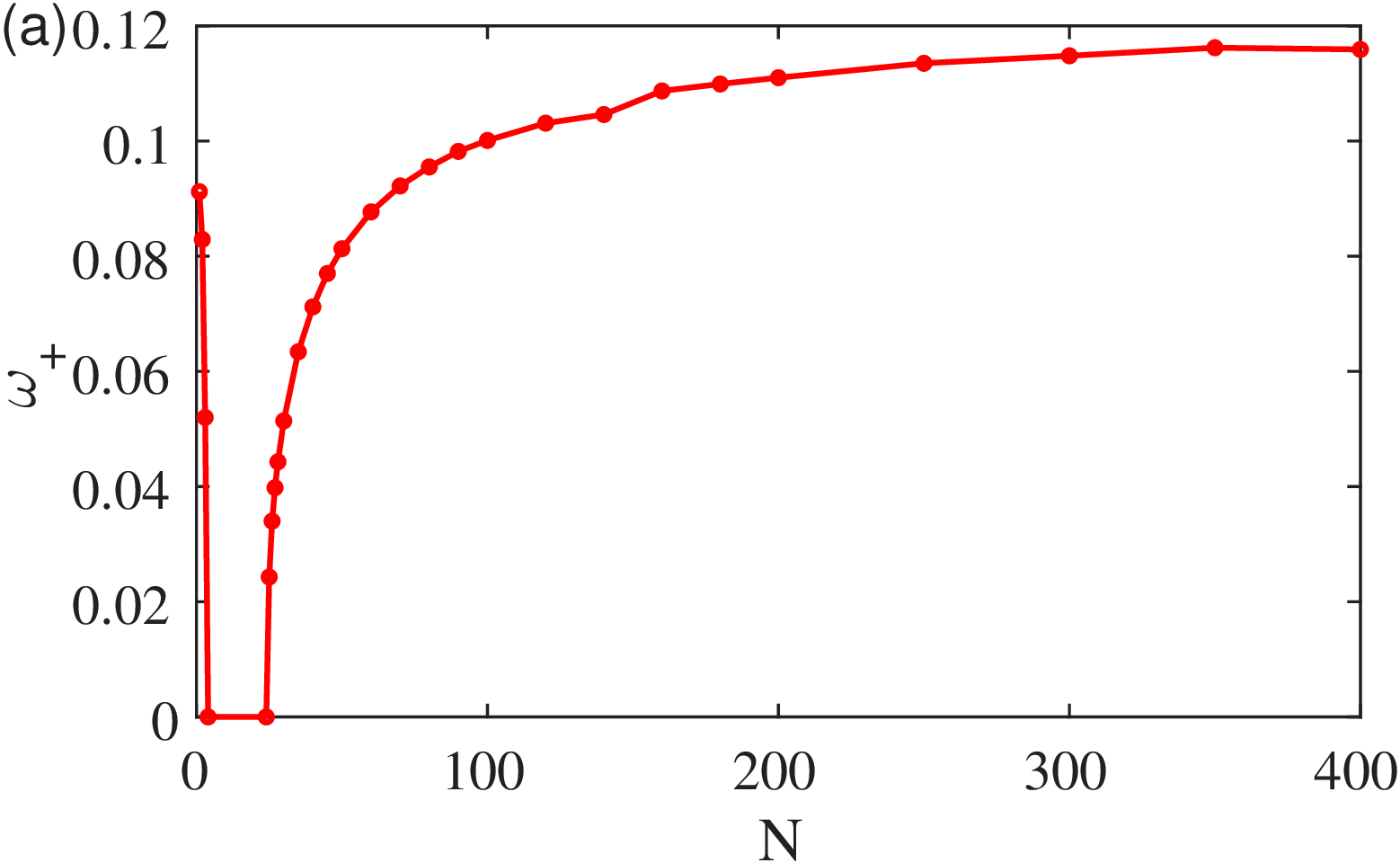}
\includegraphics[width=4.3 cm]{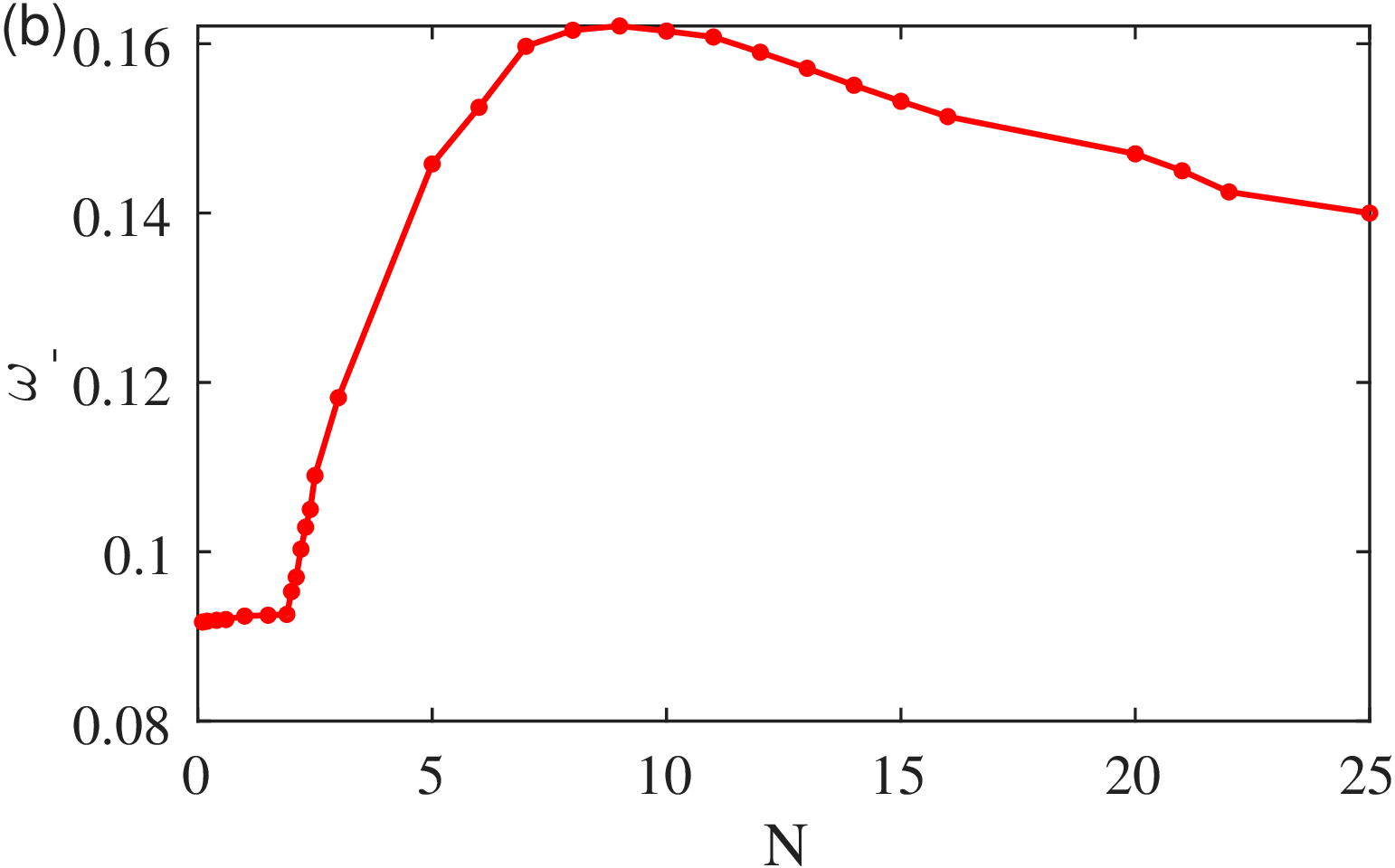}
\includegraphics[width=4.3 cm]{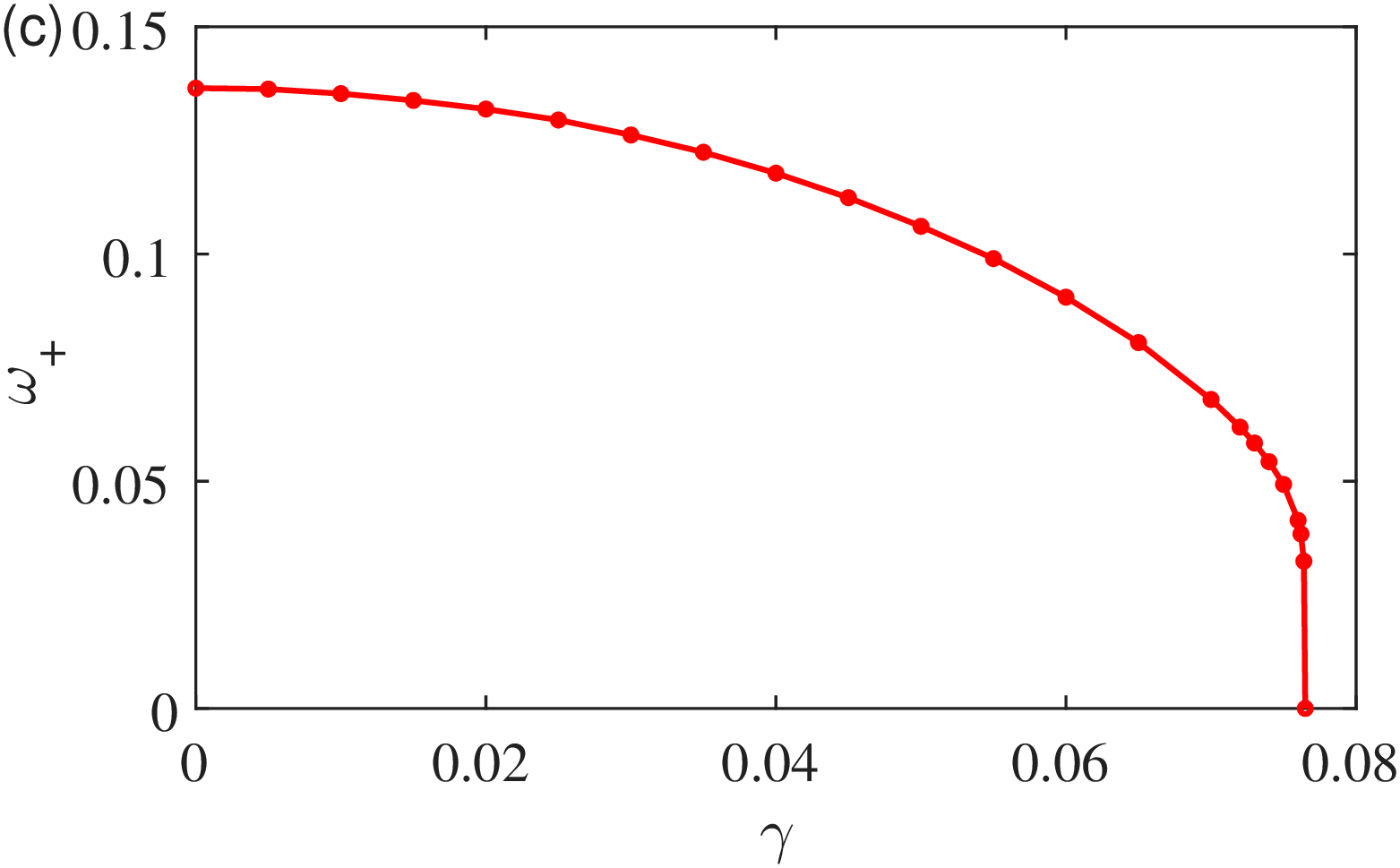}
  }
\caption{Oscillation frequencies as functions of the initial total atom number $N$ for the initial phases $\theta_+$ (a) and $\theta_-$ (b). Panel (c) shows the dependence of the Josephson frequency on the gain-loss parameter for the initial phase $\theta_+$. In all panels, the red circles are frequencies extracted from the numerical evolution, and the red solid lines connect the sampled values. In panel (a), the segment plotted at zero for approximately $4\leq N\leq24$ indicates the absence of regular JOs. It does not represent a measured zero-frequency oscillation. In panel (b), values for $N>2.4$ describe transient population oscillations before the observed disruption of the original droplet profiles. The parameters are $K=0.05$ and $\gamma=0.02$ for panels (a) and (b), and $K=0.1$ and $N=20$ for panel (c). For all panels, $g=1$ and $Z(0)=0.05$.}
\label{fig8}
\end{figure}

We then used the initially imbalanced profiles as initial conditions for real-time simulations with the split-step Fourier method (SSFM). For regular Josephson oscillations, we computed at least eight oscillation periods for each value of $N$ to determine the frequency (see Fig.~\ref{fig8}). For transient oscillations, we considered only the cycles preceding the disruption of the localized QD profiles. For the following discussion, it is noted that Eq.~(\ref{sys1}) gives the exact norm balance for spatially localized fields, assuming vanishing net boundary flux:
\begin{equation*}
\frac{dN}{dt}=2\gamma(N_1-N_2)=2\gamma NZ, \qquad
N(t)=N(0)\exp\left[2\gamma\int_0^t Z(t')\,dt'\right].
\end{equation*}
The imbalance obeys $Z_t=2\gamma(1-Z^2)+(4K/N)\operatorname{Im} \int uv^*\,dx\,dy$. Thus, population transfer depends on both the relative phase and the droplets’ spatial overlap.

We studied the oscillations for each initial phase separately. Figures~\ref{fig8}(a) and (b) show the frequencies $\omega_+$ and $\omega_-$ as functions of the initial total atom number. In Fig.~\ref{fig8}(a), the interval without regular JOs is indicated by setting the plotted frequency $\omega_+$ to zero. The limits of this region are approximately $N=4$ and $N=24$. Above this interval, $\omega_+$ increases and approaches a nearly constant value at large $N$. This behavior can be understood qualitatively from the changes in the QD density as the atom number increases. The derivative of the nonlinear chemical potential, $g(1+\ln\rho)$, changes sign at $\rho=e^{-1}$, whereas the nonlinear chemical potential itself remains negative for $\rho<1$. This change in the density response, along with variations in droplet shape and overlap, can affect population exchange. At large $N$, the nearly constant interior density is consistent with the observed frequency saturation. The droplet frequency, however, also depends on spatial collective modes and need not coincide with that of the homogeneous system in Eq.~(\ref{fr}). The recovery of regular JOs at large norms is qualitatively related to the stability recovery reported for the one-dimensional model in Ref.~\cite{Zhou2020}. The region supporting regular JOs also depends on $\gamma$, $K$, and $g$.

For the initial phase $\theta_-$ and the parameters in Fig.~\ref{fig8}(b), regular JOs persisted throughout the simulated interval only for $N\leq2.4$. For $N>2.4$, the oscillations eventually give way to disruption of the starting QD profiles. Accordingly, the plotted frequencies in Fig.~\ref{fig8}(b) characterize the transient population oscillations preceding the aforementioned disruption. The frequency rises to a maximum near $N=8$ and then decreases over the displayed range. We extended the study up to $N=100$. As $N$ increases, the number of cycles preceding disruption decreases, although the disruption time also depends on the oscillation period. We therefore do not show the frequencies for larger $N$ in Fig.~\ref{fig8}(b).

Figure~\ref{fig8}(c) shows how the gain-loss parameter $\gamma$ affects the Josephson frequency $\omega_+$. Increasing $\gamma$ reduces the frequency and thus lengthens the period of coherent population exchange. At a sufficiently large gain-loss parameter, regular Josephson oscillations are no longer observed for the specified initial conditions. For $K=0.1$ and $N=20$, this numerically identified dynamical threshold is approximately $\gamma=0.0765$, below the stationary $\mathcal{PT}$-symmetry threshold $|\gamma|=K$.

\begin{figure}[htbp]
  \centering    
    \includegraphics[width=5 cm]{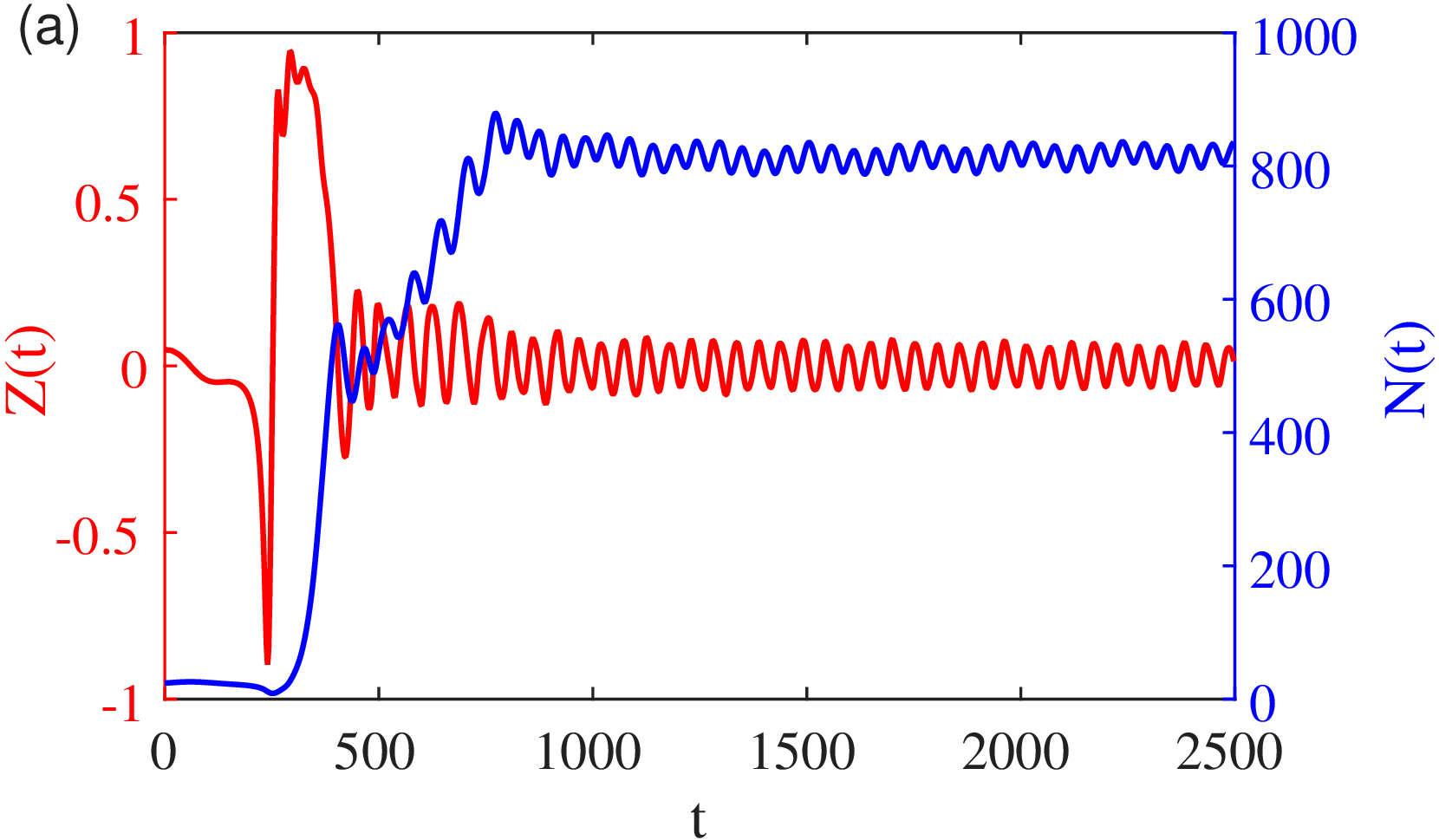}
    \includegraphics[width=5 cm]{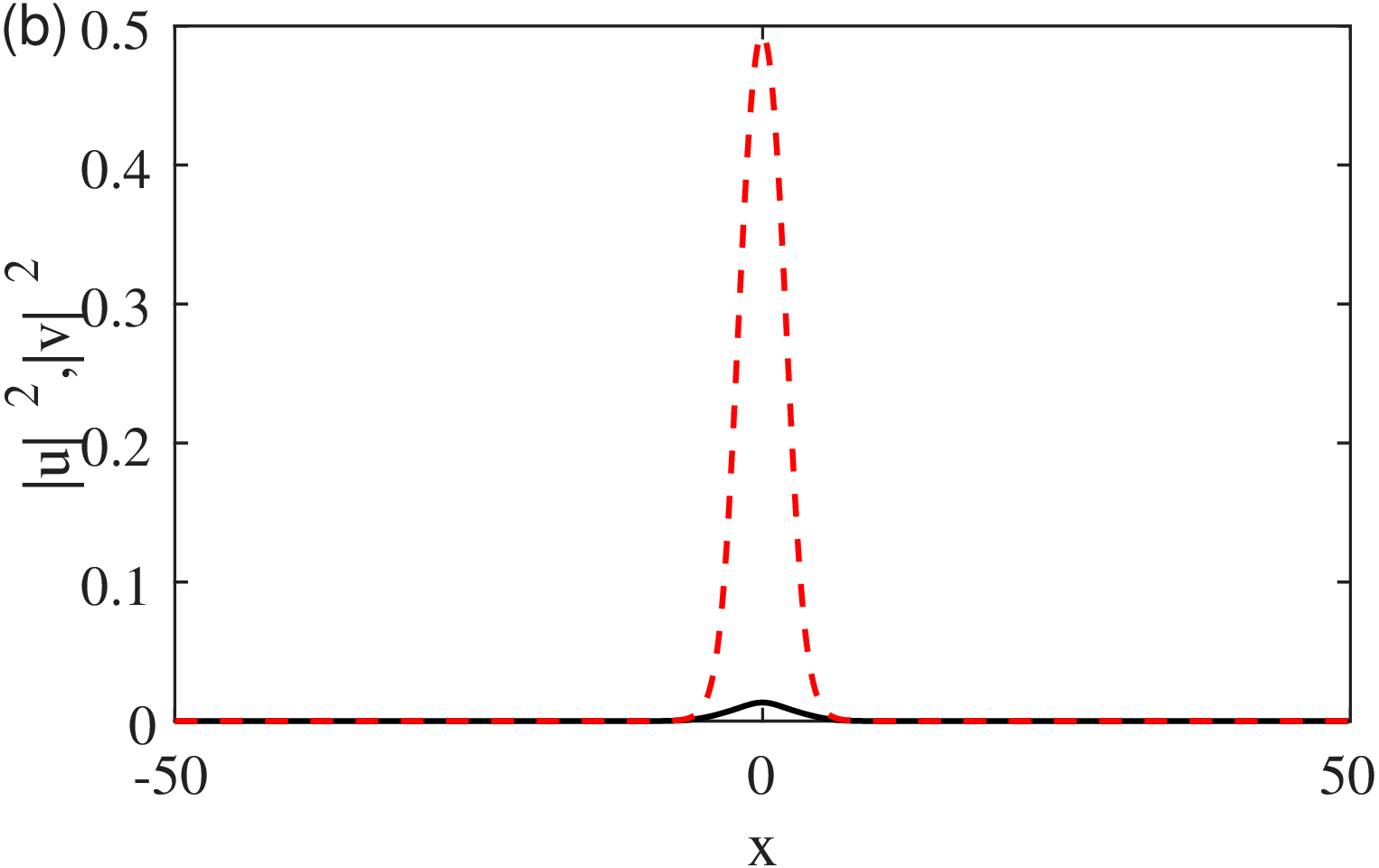}
    \vspace{0.3cm}
    \includegraphics[width=5 cm]{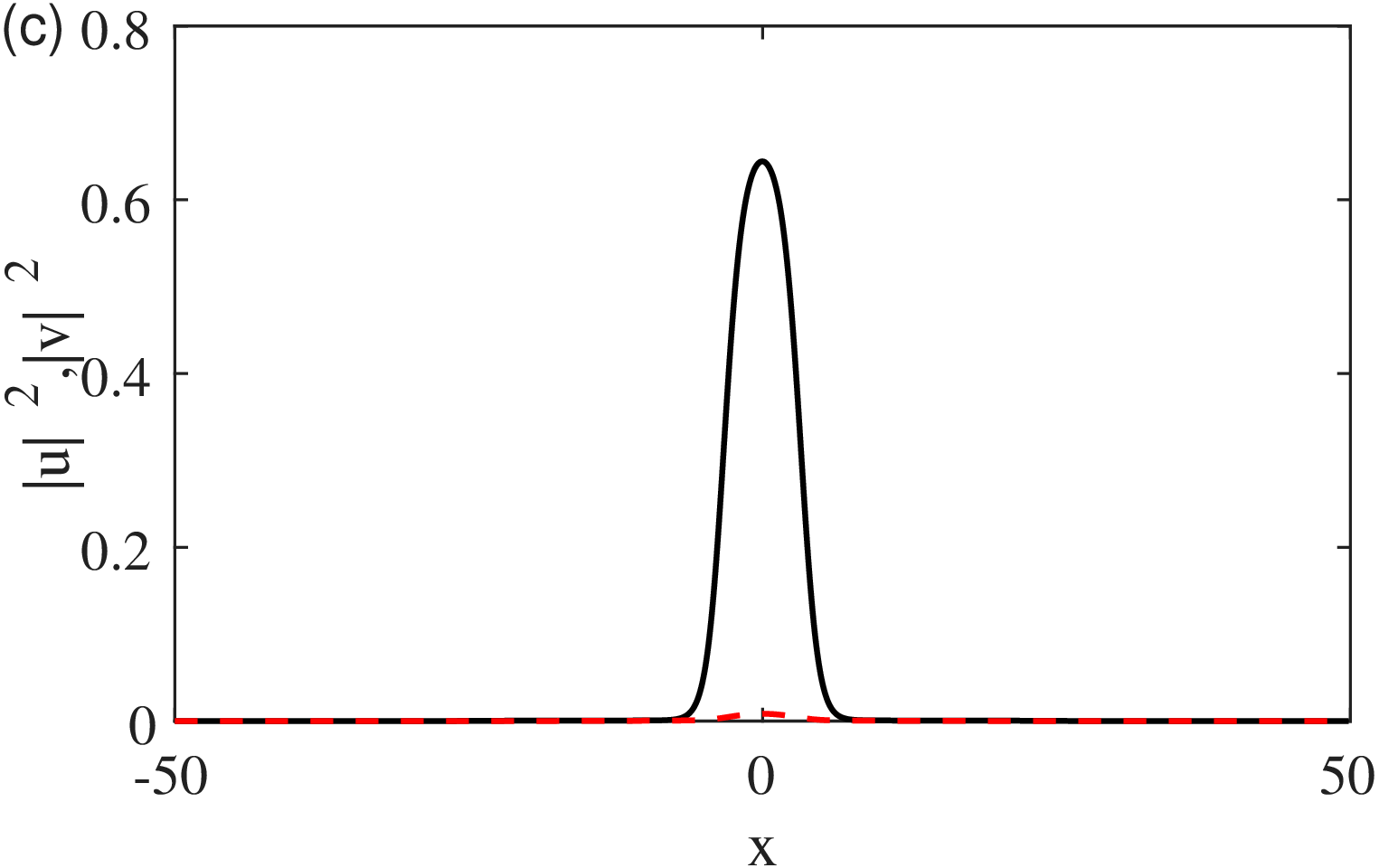}
    \includegraphics[width=5 cm]{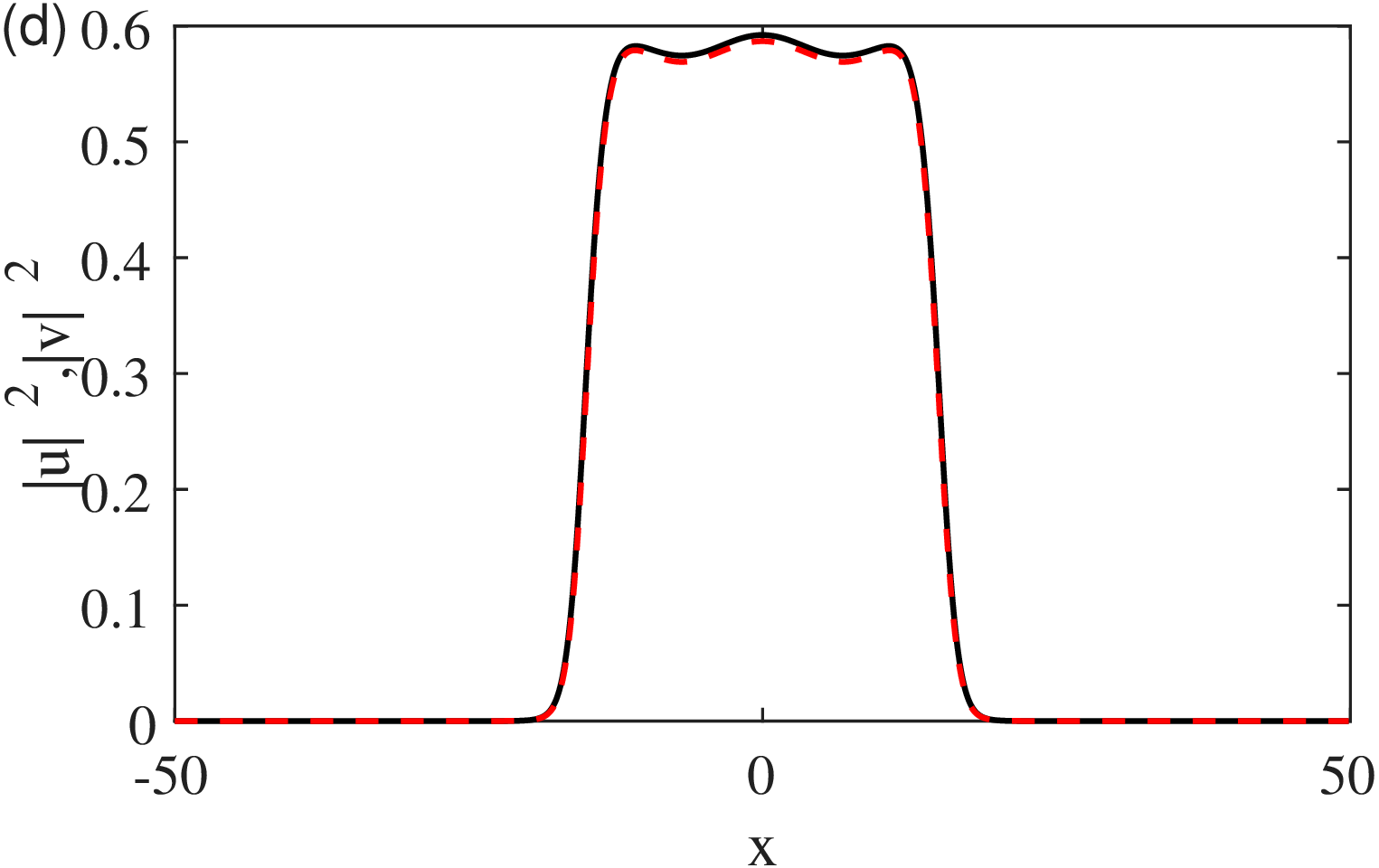}
\caption{(a) Time evolution of the atomic imbalance $Z(t)$ (red solid line, left vertical axis) and the total atom number $N(t)$ (blue solid line, right vertical axis). The axis colors correspond to those of the respective curves. (b-d) Central cross-sections of the QD densities along the $x$ direction at $t=240$ (b), $t=292$ (c), and $t=2500$ (d). The black solid lines represent $|u(x,0,t)|^2$ in the gain channel, while the red dashed lines represent $|v(x,0,t)|^2$ in the loss channel. The density is concentrated predominantly in the loss core in panel (b) and in the gain core in panel (c). The two broadened profiles nearly overlap in panel (d). Here, the initial total atom number is $N=24$, and $g=1$, $K=0.05$, $\gamma=0.02$, $\theta(0)=-\arcsin(\gamma/K)$, and $Z(0)=0.05$.}
\label{fig9}
\end{figure}

To understand the dynamics near the boundary of regular JOs for the $\theta_+$ phase, we consider QDs with an initial total atom number $N=24$ (Fig.~\ref{fig9}). As shown in Fig.~\ref{fig9}(a), the imbalance initially undergoes large population transfers with strongly varying amplitudes before developing smaller, nearly regular oscillations. The total norm increases substantially from $N(0)=24$ and later fluctuates around $N\approx800$, approximately coinciding with the onset of regular oscillations. Their angular frequency, estimated from the late-time dynamics, is approximately $0.12$, close to the large-$N$ values in Fig.~\ref{fig8}(a). The norm balance shows that the amplification results from a positive time integral of $Z(t)$. Once nearly balanced oscillations are established, the mean imbalance is much smaller. These observations suggest a gain-induced transition to the large-droplet regime, in which the droplets broaden while their interior densities remain nearly constant. The norm stays approximately bounded over the simulated interval, although the model has no explicit gain-saturation term. The central density profiles at $t=240$ and $t=292$ demonstrate this exchange. At $t=240$ (Fig.~\ref{fig9}(b)), the majority of the atoms are in the loss core, and at $t=292$ (Fig.~\ref{fig9}(c)) they are in the gain core. These large-amplitude population transfers are accompanied by large variations in the total norm, with the JOs remaining nearly regular as the system moves into the large-droplet regime. At later times, both QDs broaden considerably and develop slightly distorted flat-top profiles while remaining spatially localized at the time of the display (Fig.~\ref{fig9}(d)).
\begin{figure}[htbp]
  \centerline{ \includegraphics[width=5 cm]{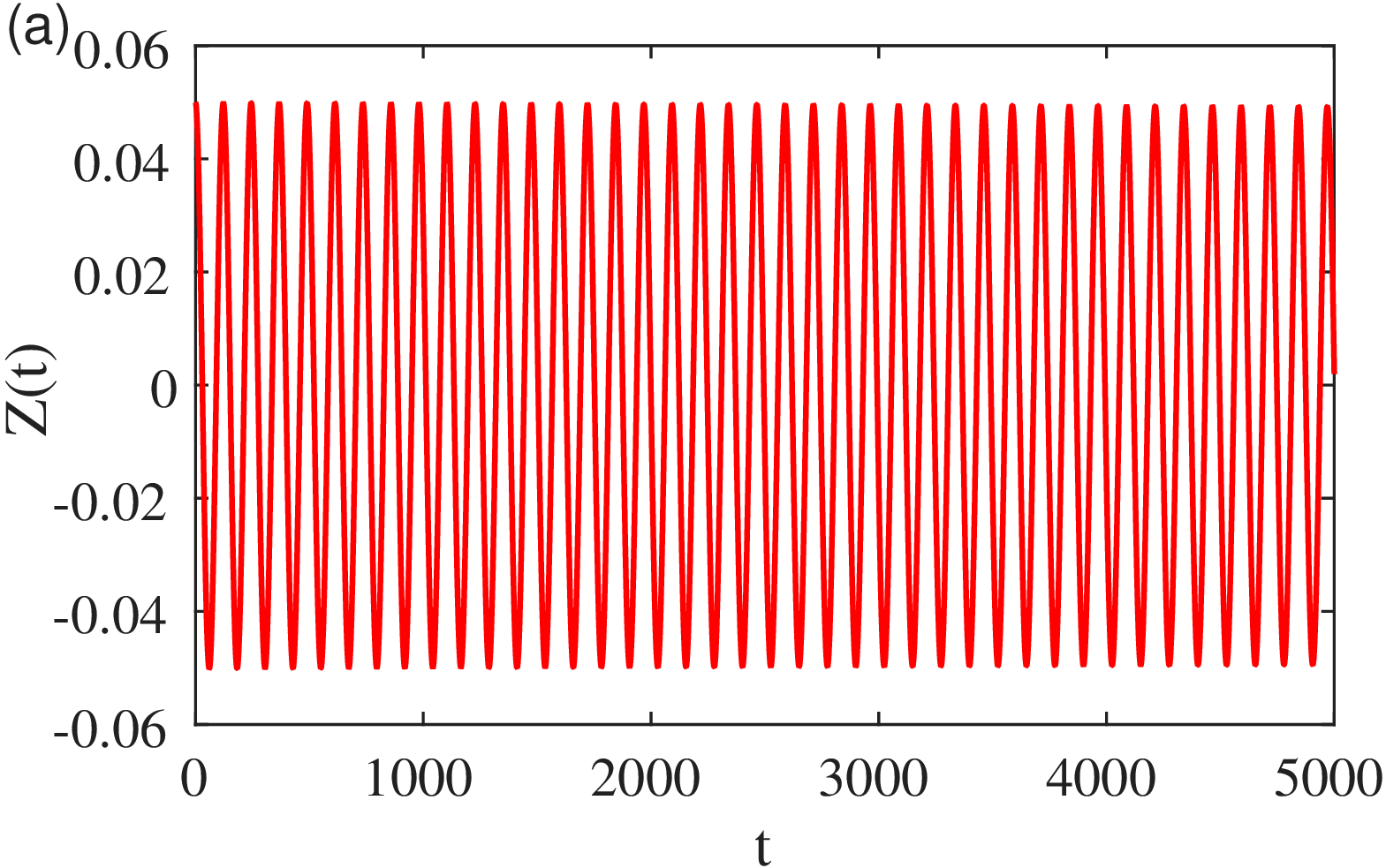}  
  \includegraphics[width=5 cm]{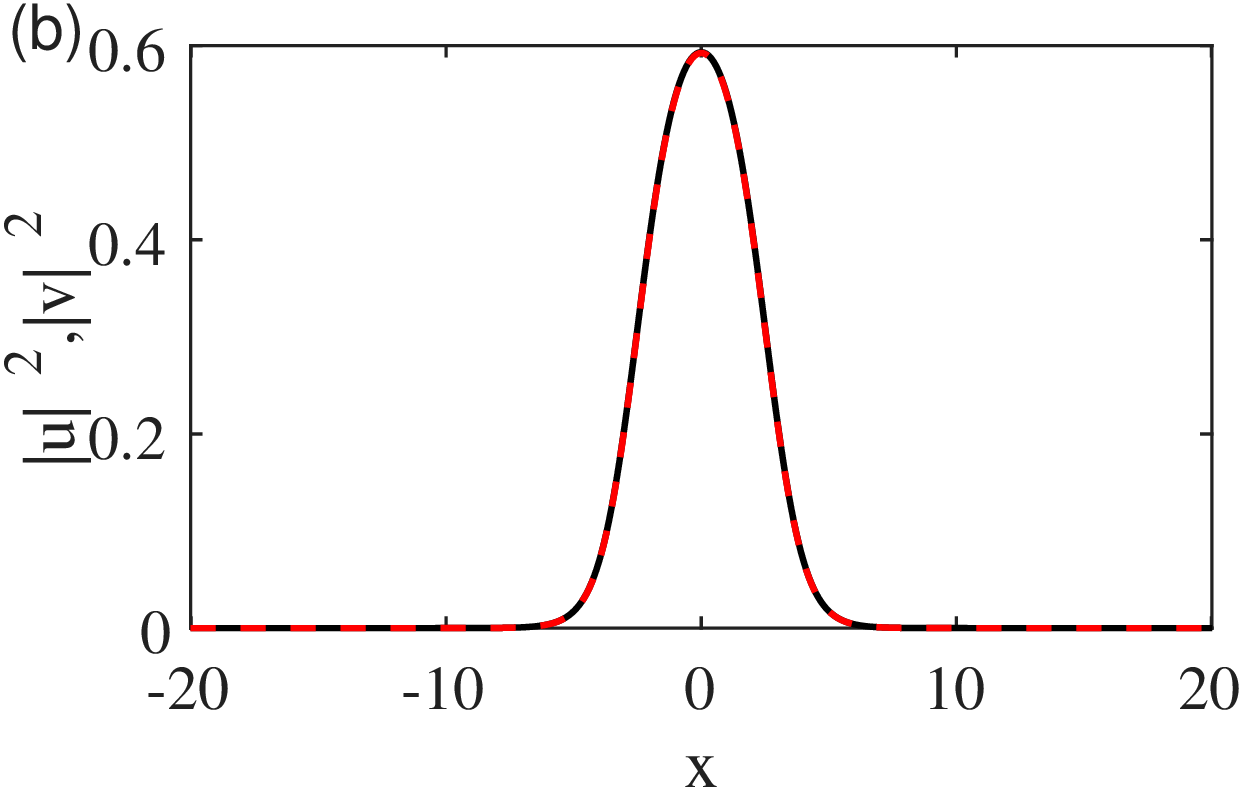} 
 }
\caption{Time evolution of the atomic imbalance $Z(t)$ (red solid line) in panel (a) and central QD density profiles along the $x$ direction at the final simulation time $t=5000$ in panel (b), for an initial total atom number $N=30$. In panel (b), the red dashed and black solid lines represent $|v(x,0,t)|^2$ in the loss core and $|u(x,0,t)|^2$ in the gain core, respectively. The two profiles nearly overlap. Here, $g=1$, $K=0.05$, $\gamma=0.02$, $\theta(0)=-\arcsin(\gamma/K)$, and $Z(0)=0.05$.}
\label{fig10}
\end{figure}

We also examined the long-time dynamics within the region of regular JOs (Fig.~\ref{fig10}). The population imbalance exhibits regular small-amplitude oscillations up to $t=5000$, while the final density profiles remain spatially localized and nearly overlap. To further examine the robustness of the QDs, we introduced small-amplitude random perturbations of order $10^{-3}$ into their initial wave functions. In the subsequent evolution, these perturbations did not produce noticeable persistent deformation or destabilization of the droplets. The absence of noticeable deformation supports the dynamical robustness of the QDs against the tested perturbations over the simulated time interval.
Together, these simulations indicate a close association between regular JOs and droplet robustness over the observation times considered. A spatial stability analysis would be needed to establish spectral stability.

\begin{figure}[htbp]
    \centering
    \includegraphics[width=4.7 cm]{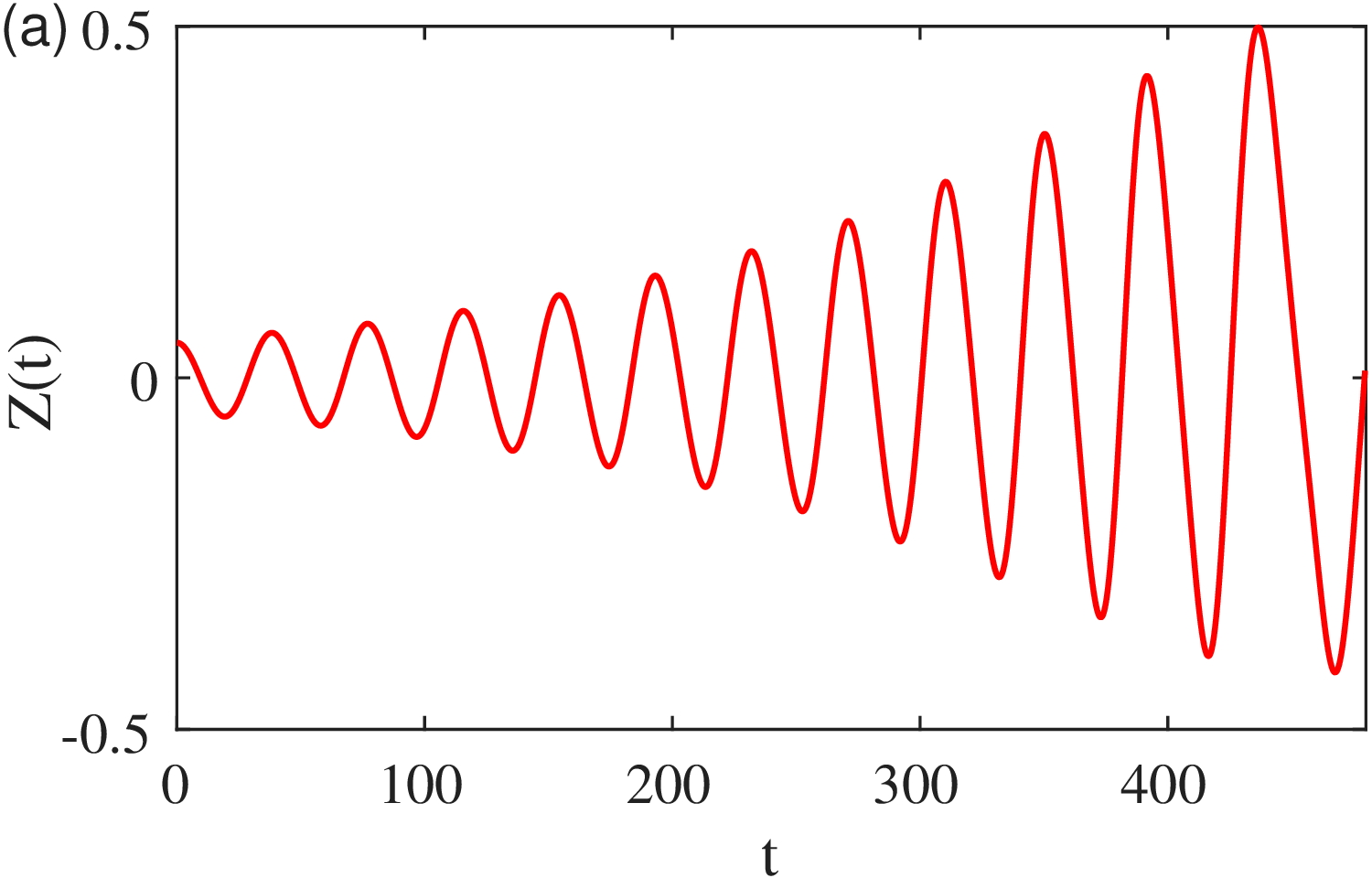}
    \includegraphics[width=8.2 cm]{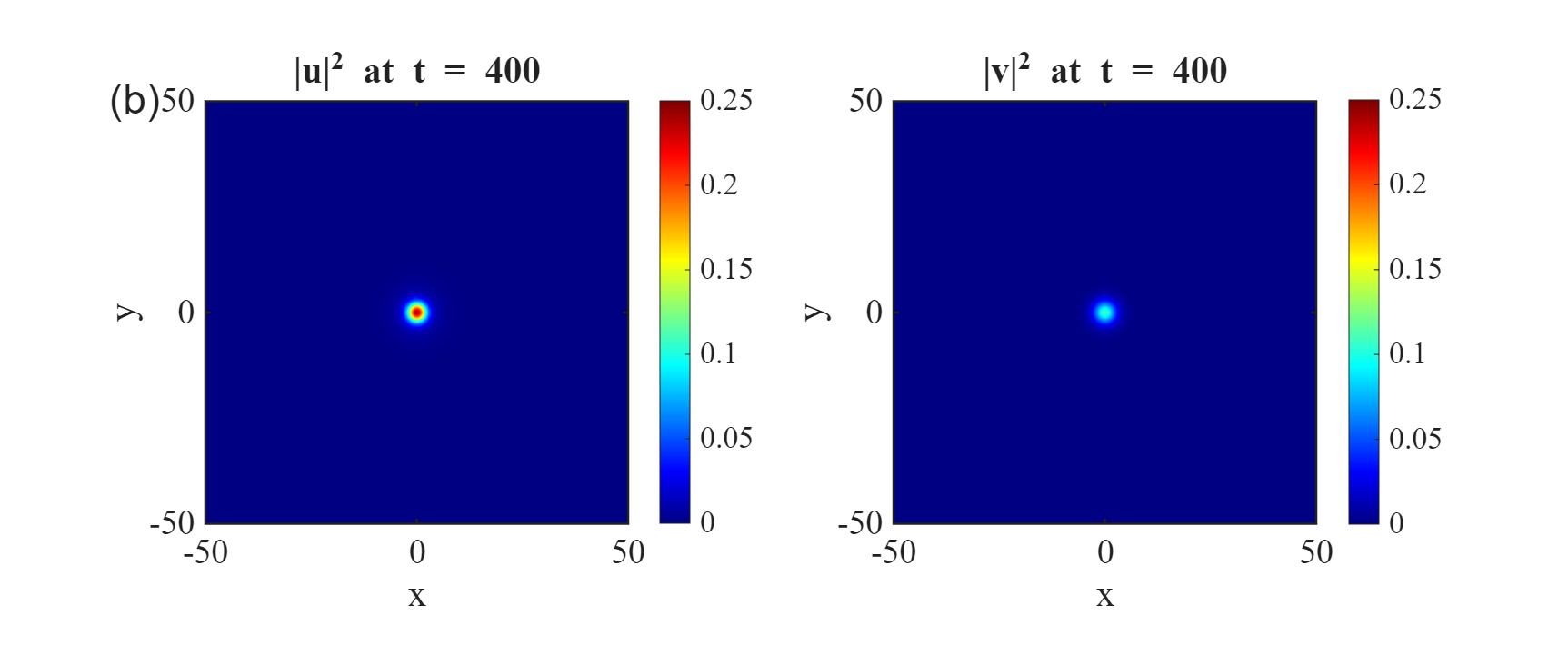}
    \vspace{0.3cm}
    \includegraphics[width=8.2 cm]{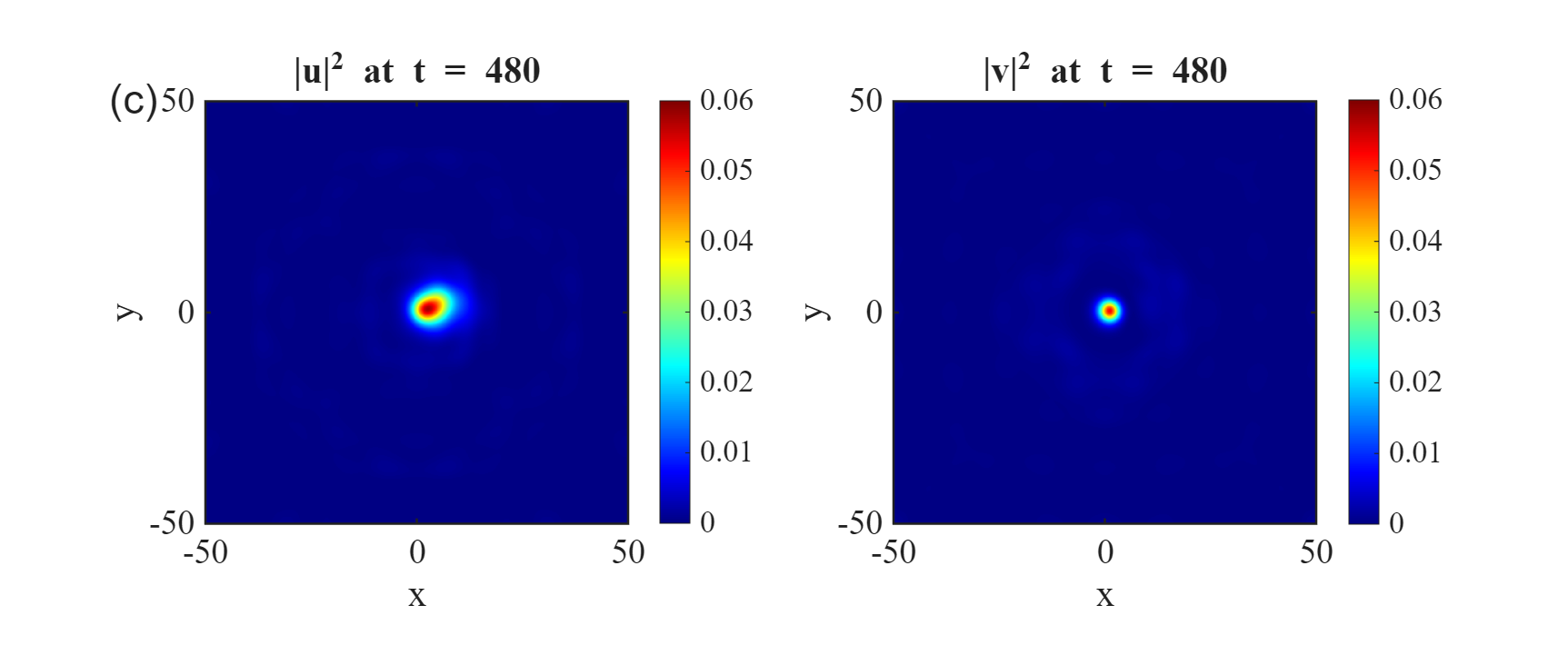}
    \caption{Dynamics of the atomic imbalance $Z(t)$ (red solid line) in panel (a) and the two-dimensional QD density profiles at $t=400$ (b) and $t=480$ (c). In panels (b) and (c), the left and right maps show $|u(x,y,t)|^2$ in the gain core and $|v(x,y,t)|^2$ in the loss core, respectively. The color bars indicate the local density and use different scales at the two times. Here, the initial total atom number is $N=8$, $g=1$, $K=0.05$, $\gamma=0.02$, $\theta(0)=\pi+\arcsin(\gamma/K)$, and $Z(0)=0.05$.}
    \label{fig11}
\end{figure}

For the $\theta_-$ phase, Fig.~\ref{fig11} illustrates the droplet dynamics outside the region of regular JOs. The amplitude of $Z(t)$ increases over successive cycles (Fig.~\ref{fig11}(a)). The QDs are still spatially localized at $t=400$ (Fig.~\ref{fig11}(b)), but by $t=480$ they develop broader, displaced density distributions with much lower peak densities (Fig.~\ref{fig11}(c)). Relative displacement can reduce the spatial overlap and therefore alter the tunneling current. The density snapshots demonstrate disruption of the original QD profiles.
\begin{figure}[htbp]
  \centerline{
  \includegraphics[width=4.3 cm]{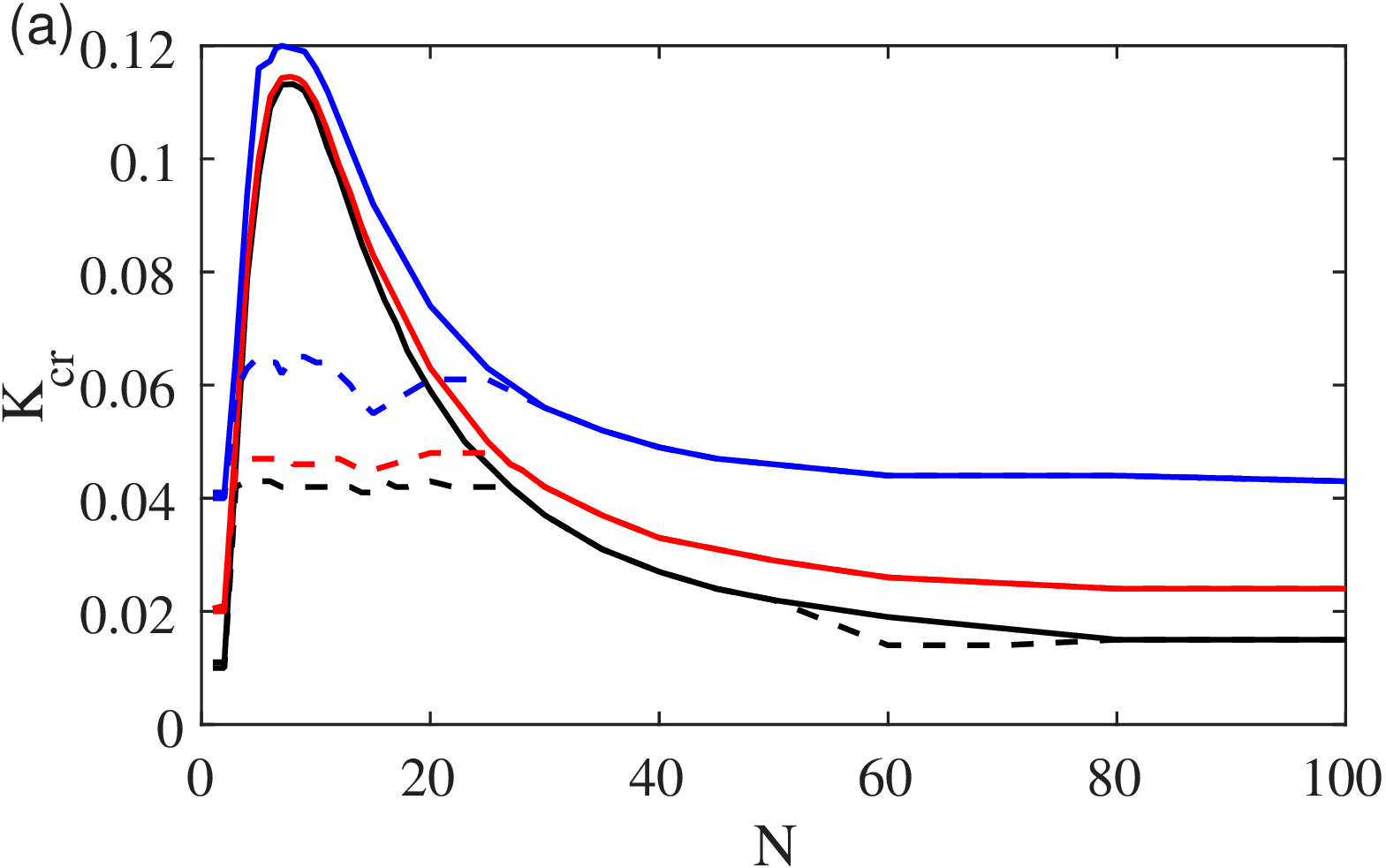}
  \includegraphics[width=4.3 cm]{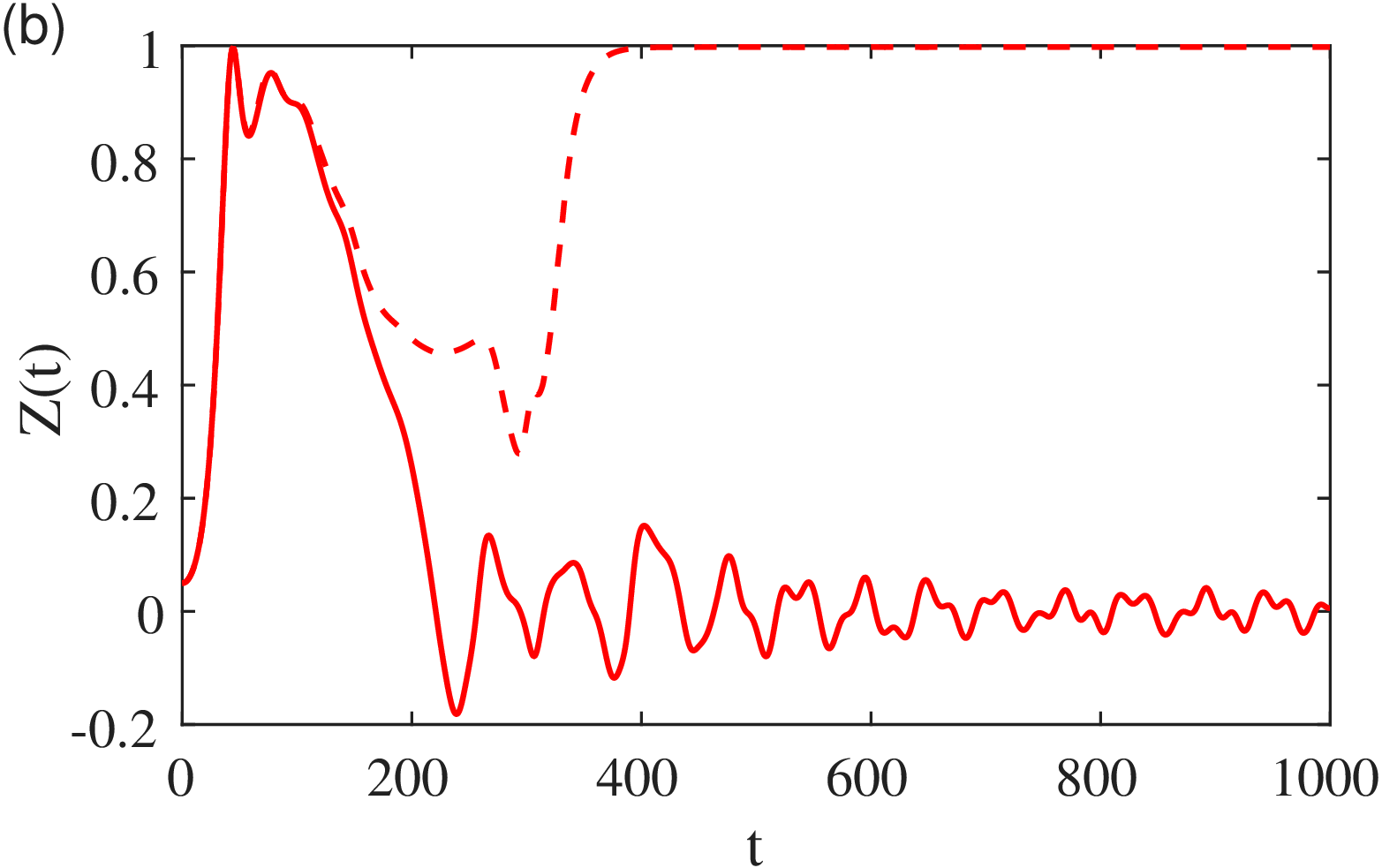}
  \includegraphics[width=4.3 cm]{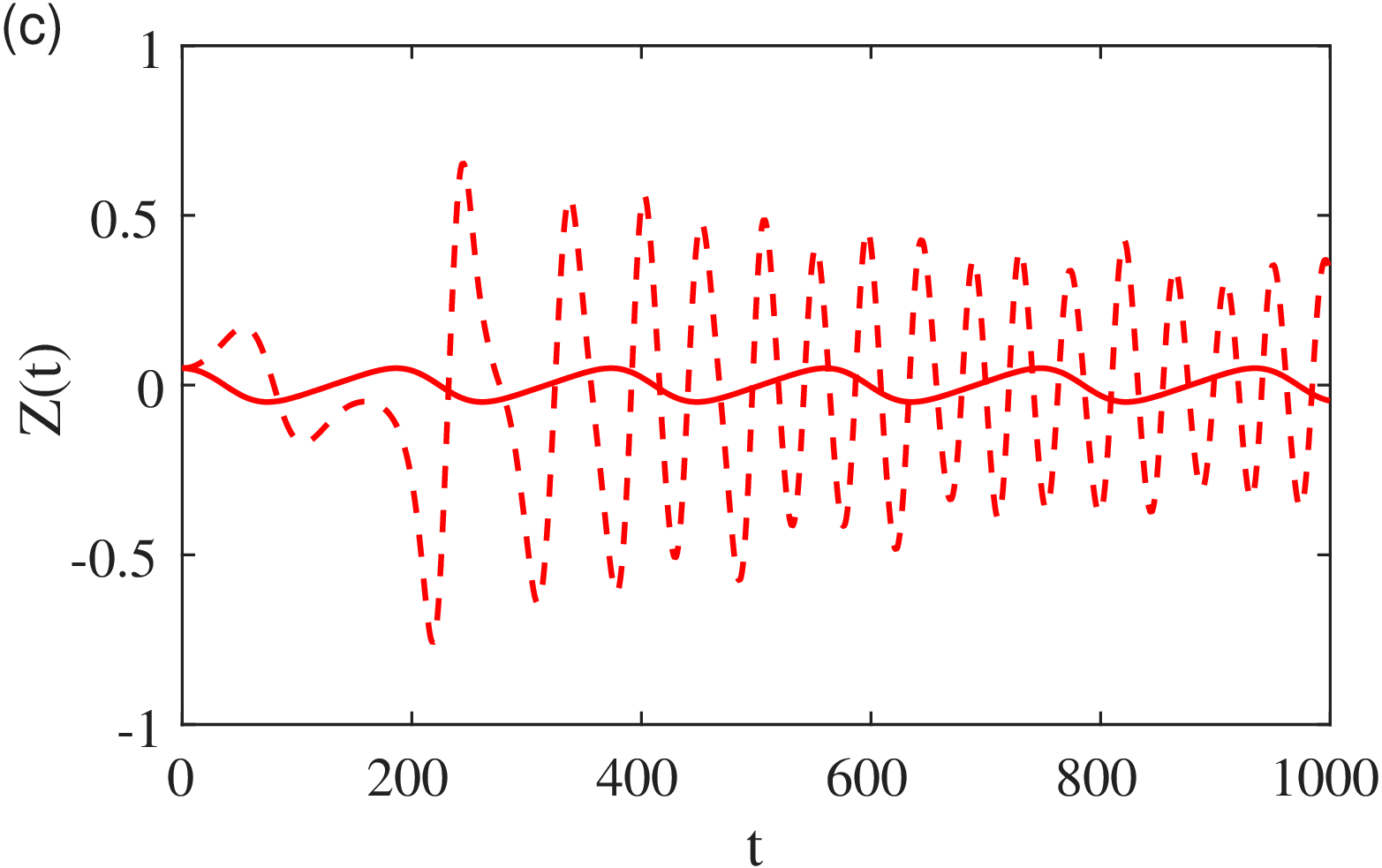}
  }
\caption{
(a) Dependence of the critical tunneling parameter $K_{cr}$ on the initial total number of atoms $N$ for different values of the gain-loss parameter: $\gamma=0.01$ (black solid and dashed lines), $\gamma=0.02$ (red solid and dashed lines), and $\gamma=0.04$ (blue solid and dashed lines). For each color, the solid line marks the onset of regular JOs according to the $5\%$ cycle-amplitude criterion described in the text. In contrast, the dashed line marks the threshold below which the population becomes predominantly localized in the gain channel. (b-c) Dynamics of the atomic imbalance $Z(t)$ for the initial total atom number $N=10$ and different values of $K$ at $\gamma=0.02$: $K=0.046$ and $0.047$ in panel (b), corresponding to the red dashed and solid lines, respectively, and $K=0.1$ and $0.11$ in panel (c), corresponding to the red dashed and solid lines, respectively. Here, $g=1$, $\theta(0)=-\arcsin(\gamma/K)$, and $Z(0)=0.05$.
}
\label{fig12}
\end{figure}

To characterize the transition from localized population dynamics to regular JOs we have calculated the critical tunneling parameter as a function of the initial total atom number for various values of $\gamma$. The solid lines in Fig.~\ref{fig12}(a) represent the numerically determined tunneling values above which regular JOs are observed for the given initial conditions and observation interval. The dashed lines represent a second threshold below which the population is predominantly localized in the gain core for the initial conditions considered. These are the dynamical localization thresholds and should not be confused with the stationary PT-symmetry threshold $|\gamma|=K$.

The region between the curves corresponds to the onset of regular JOs as shown in Fig.~\ref{fig9}(a). In this region, the amplitude of $Z(t)$ varies considerably from one oscillation to the next. As K approaches the solid line, the variation in amplitude from one oscillation to the next diminishes, and the norm stays very close to its initial value throughout the observation time. We use a $5\%$ threshold on the relative difference between successive oscillation amplitudes to identify regular oscillations. The total norm in the regular oscillation cases also varies very little around its initial value. As the initial total atom number $N(0)$ is increased, the intermediate region shrinks progressively over the parameter range considered. The transition from population localization to regular Josephson oscillations therefore becomes increasingly sharp. The numerical thresholds, of course, depend on the initial perturbation, the length of the time window, and the classification criterion.

We calculated the thresholds up to $N=400$, but show only $N\leq 100$, as the critical values don't change much beyond that. Figures~\ref{fig12}(b) and (c) show what happens to the imbalance dynamics in the vicinity of the two thresholds. In panel (b), $Z$ approaches unity for $K=0.046$ (dashed curve), corresponding to localization in the gain core. For $K=0.047$ (solid curve), population exchange recommences with an oscillating amplitude that varies. In panel (c), the dashed curve for $K=0.1$ shows large population oscillations with widely varying amplitudes, the solid curve for $K=0.11$ shows small-amplitude regular JOs.

\begin{figure}[htbp]
  \centerline{ \includegraphics[width=6 cm]{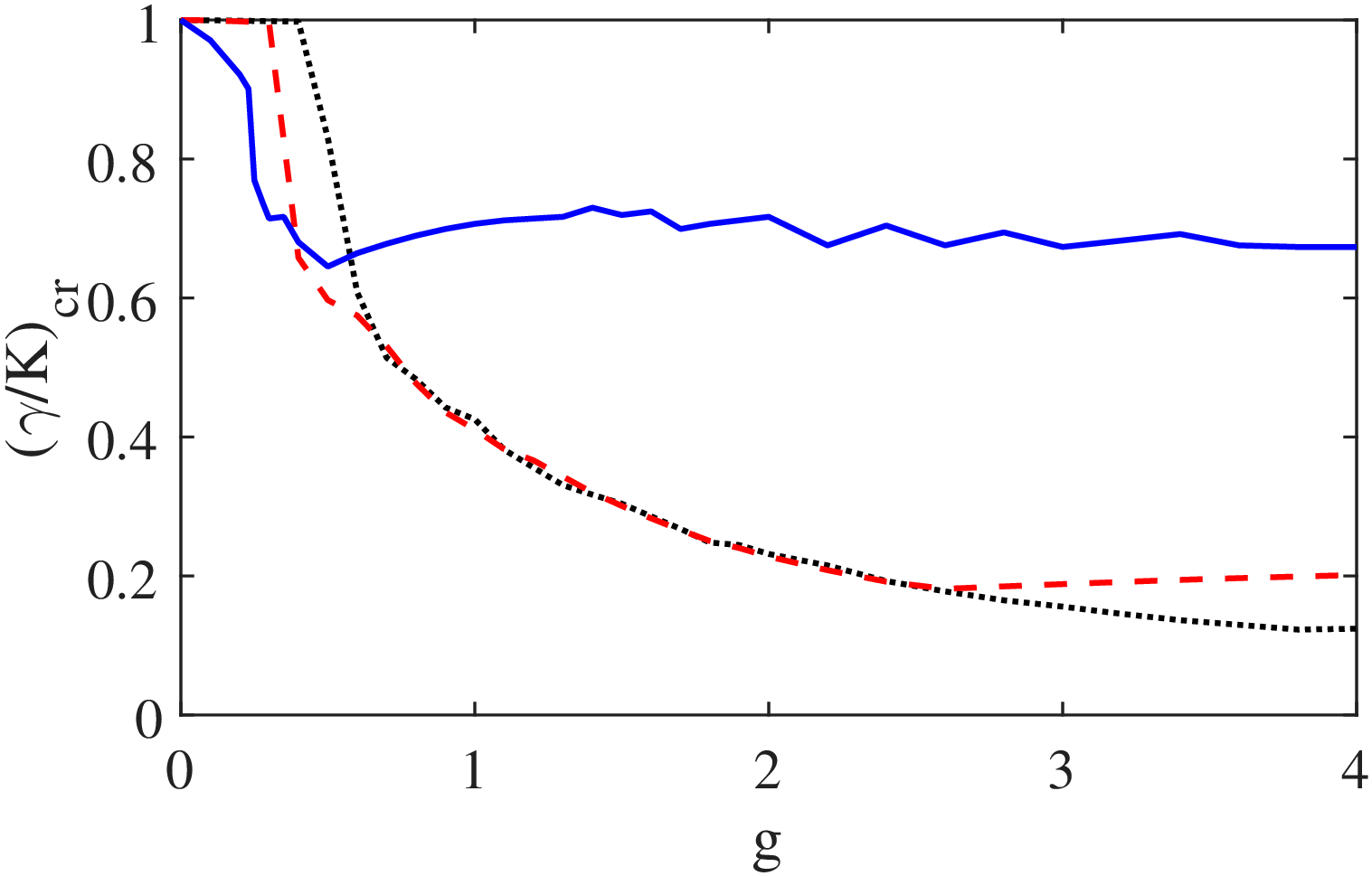}}
\caption{Critical ratio $(\gamma/K)_{cr}$ for dynamical population localization as a function of the nonlinear parameter $g$ for the initial total atom numbers $N=5$ (black dotted line), $N=10$ (red dashed line), and $N=50$ (blue solid line). For each curve, $\gamma=0.02$ is fixed and $K$ is varied to locate the threshold. Here, $\theta(0)=-\arcsin(\gamma/K)$ and $Z(0)=0.05$.
}
\label{fig13}
\end{figure}

In the linear two-core system, the eigenvalues are real for $|\gamma|/K<1$ and coalesce at $|\gamma|/K=1$. This ratio also marks the coalescence of the two balanced stationary phases in the nonlinear model. For the nonlinear droplet dynamics considered here, localization in the gain channel can develop below this ratio. The effective logarithmic nonlinearity affects the density profiles and relative phase of the QDs. By influencing spatial overlap and the tunneling current, the nonlinearity can prevent tunneling from compensating for gain and loss, leading to population localization in the gain core. The critical ratio $(\gamma/K)_{\mathrm{cr}}$ therefore depends on the nonlinear parameter $g$ and the initial atom number. We determine this ratio by varying $K$ while fixing $\gamma$ at $0.02$. Figure~\ref{fig13} shows the results for $N=5$, $10$, and $50$. As illustrated in Fig.~\ref{fig13}, $(\gamma/K)_{cr}$ decreases at small $g$ and approaches approximately saturated levels at larger $g$, with residual nonmonotonic variation for $N=50$. The approximate saturation is consistent with the approach to the flat-top regime, whose bulk density $e^{-1/2}$ is independent of $g$ in the adopted dimensionless units. For $g>0$, however, the transformation $(x,y)\to\sqrt{g}(x,y)$ and $t\to gt$ maps Eq.~(\ref{sys1}) to the unit-$g$ model with total norm $gN$, tunneling coefficient $K/g$, and gain-loss coefficient $\gamma/g$. Varying $g$ thus changes both the droplet width and the relative dynamical scales, which can influence the threshold. Exactly $g=0$ does not support free self-bound droplets. 
%When applying these results to a tightly confined gas, the validity of the two-dimensional approximation must also be checked at large $g$.

\section{Conclusion}
\label{Conc}
We investigated the dynamics of a two-component Bose-Einstein condensate confined in a two-dimensional $\mathcal{PT}$-symmetric dual-core trap, including beyond-mean-field effects. The system is described by two tunnel-coupled extended Gross-Pitaevskii equations with Lee-Huang-Yang correction terms.

For homogeneous condensates, we analyzed the transverse linear stability of stationary states against spatially uniform perturbations. We determined the conditions for small-amplitude JOs in terms of the atomic density, tunneling strength, and gain-loss parameter. In the parameter domains considered, the JO frequencies decrease as the gain-loss strength increases. Outside the region of small-amplitude transverse oscillations, we identified two types of dynamics for the initial conditions considered: (i) strongly anharmonic, periodic population oscillations and (ii) localization of atoms predominantly in the gain core. These dynamical regimes depend on the system parameters and initial conditions. The analytically obtained threshold densities and small-amplitude JO frequencies agree with the homogeneous numerical simulation results.

For spatially localized QDs, we numerically identified the parameter ranges supporting regular JOs and determined the corresponding frequencies. Extended simulations show that droplets in these regions remain robust against the considered perturbations. For the stationary phase $\theta_+$, we identified two numerical tunneling thresholds for the specified initial conditions: the onset of regular JOs and dynamical localization in the gain core. The intermediate region between the thresholds is characterized by population oscillations with strongly varying amplitudes, which can be accompanied by droplet deformation. In this region, a positive time-integrated imbalance can increase the total norm. In the example studied, the amplification drives the system to the large-droplet regime, and nearly regular oscillations recover at a frequency close to the large-norm value. The intermediate region becomes narrower as the initial total atom number increases within the studied range. Below the lower threshold, atoms become predominantly localized in the gain core. The critical gain-loss-to-tunneling ratio depends strongly on the nonlinear parameter $g$ and the initial atom number. This ratio generally decreases at small $g$ and approaches an approximately constant level at larger $g$ in the range studied. These dynamical thresholds should be distinguished from the stationary $\mathcal{PT}$-symmetry threshold $|\gamma|=K$.

Several extensions of the present study are possible. In particular, it would be interesting to investigate how time-dependent gain-loss strength and tunneling strength affect JOs, stability, and QD localization. The analysis could also be extended to vortex quantum droplets in $\mathcal{PT}$-symmetric dual-core traps to explore their tunneling dynamics and stability. Finally, generalizing the model to more than two coupled cores may reveal additional dynamical regimes in multicore $\mathcal{PT}$-symmetric configurations.

\section*{Acknowledgements}
This work has been supported by the State Budget of the Republic of Uzbekistan (Grant No. 2026 year award).

%\bibliography{references_epj}

 \end{document}